\documentclass[aps,twocolumn,superscriptaddress,reprint,nofootinbib]{revtex4-2} % prb,

\usepackage{graphicx}% Include figure files
\usepackage{dcolumn}% Align table columns on decimal points
\usepackage{bm}% bold math
\usepackage[dvipsnames]{xcolor}
\usepackage{siunitx}
\usepackage[hidelinks]{hyperref}% add hypertext capabilities
\usepackage{xcolor}
\usepackage{amsmath}
\usepackage{float}
\usepackage{cleveref}
\usepackage[version=3]{mhchem}
\usepackage{booktabs}
\usepackage{multirow}
\usepackage{tikz}
\usetikzlibrary{decorations.pathreplacing}
\usetikzlibrary{positioning}
\usetikzlibrary{svg.path}

\definecolor{myred}{RGB}{220,74,55}

\graphicspath{{250104_figures/}}

\newcommand{\scf}{\textit{f}}
\newcommand{\ccf}{$f_I$}
\newcommand{\supp}{Supplementary Information}

\DeclareSIUnit \electron{\text{e}}
\DeclareSIUnit \angstrom{\text{\AA}}
\DeclareSIUnit \atom{\text{atom}}
\begin{document}

\title{Superionic lithium-ion transport in the argyrodite \ce{Li6PS5Cl} \\resembles a supercooled fluid}

\author{Andrey D. Poletayev}
\email{andrey.poletayev@gmail.com}
\affiliation{Materials, University of Oxford, Oxford, OX1 3PH, United Kingdom}
\affiliation{The Faraday Institution, Quad One, Harwell Science and Innovation Campus, Didcot, OX11 0RA, United Kingdom}
\affiliation{Department of Chemistry, Imperial College, London, W12 0BZ, United Kingdom}

\author{M. Saiful Islam}
\affiliation{Materials, University of Oxford, Oxford, OX1 3PH, United Kingdom}
\affiliation{The Faraday Institution, Quad One, Harwell Science and Innovation Campus, Didcot, OX11 0RA, United Kingdom}

\author{Benjamin J. Morgan}
\email{b.j.morgan@bath.ac.uk}
\affiliation{The Faraday Institution, Quad One, Harwell Science and Innovation Campus, Didcot, OX11 0RA, United Kingdom}
\affiliation{Department of Chemistry, University of Bath, Claverton Down, Bath, BA2 7AY, United Kingdom}

\date{\today}

\begin{abstract}
Models of solid-state ion conduction commonly treat macroscopic transport as arising from mobile ions making independent, memoryless hops through a fixed energy landscape set by the host framework. Interactions between the mobile ions themselves have been more challenging to pin down. Here we test this picture for the archetypal argyrodite \ce{Li6PS5Cl} using machine-learning molecular dynamics simulations. In aggregate, the activation energy for transport and its non-Arrhenius behaviour come less from how often ions hop than from how frequently the correlated hops cancel out. Most ion hops rapidly reverse. The non-returning hops reflect a collective relaxation of the mobile ions: their residence times follow a stretched exponential, as for relaxation in supercooled fluids, with a mean approximating the onset of the Jonscher conductivity dispersion. Longer-range ion "translation paths" show that string-like and loop-like motions around S cages are detrimental rather than beneficial to conductivity, whereas Cl cages facilitate transport most effectively despite hosting fewer total hops. Wherever correlations between hops are significant, as is likely when mobile ions are concentrated, activation energies for transport cannot be predicted from memoryless hopping through a host-dominated energy landscape. Our hop-level picture of collective relaxation informs material design and the interpretation of experimental probes. 
\end{abstract}

\maketitle

\section*{Main}

Solid-state ion transport bridges the static structure with delocalised atomic vibrations characteristic of solids with localised but aperiodic atomic translations characteristic of fluids. Solid-state ion conductors see valuable applications in high-energy-density and high-safety energy storage devices. Specifically, to realise high-loading cathode composites with competitive device-level energy densities, the all-solid-state batteries field seeks solid-state ionic conductivities matching those of liquid electrolytes at \qty{10}{mS.cm^{-1}} \cite{Janek.2023.challenges}. 

Early studies discovered so-called ``superionic" materials with conductivities rivalling those of liquids, at least at elevated temperatures \cite{Boyce.1979.superionic}, and drew parallels to liquids already in the 1970s.
However, the design of modern solid-state ion conductors has focused on solid-state structural descriptors such as polyhedral bottlenecks, lattice softness, or phonon frequencies \cite{Wang.2015.design, Bachman.2016.solid, Jun.2024.diffusion, Muy.2021.phonon, Ohno.2020.materials}. An emphasis on tuning the immobile host implicitly assumes mobile-ion dynamics giving rise to conductivity are memoryless, or Markovian. That is, mobile ions jump or hop between crystallographic sites across bottlenecks set by the host framework \cite{Wang.2015.design, Bachman.2016.solid} independent of past history such as waiting times, previous sites, or other mobile ions' previous hops \cite{Haus.1987.diffusion, Mehrer.2007.diffusion}. A related assumption is that the highest-barrier hop on the host network's lowest-barrier percolating path is rate-limiting for long-range transport and sets its overall Arrhenius activation energy \cite{Wang.2015.design, DeKlerk.2016.diffusion}. These assumptions and the overall structure-driven approach are most appropriate when interactions between mobile ions and their host framework dominate over mobile-mobile ones, or when mobile charge carriers are dilute \cite{Boyce.1979.superionic, Dieterich.1980.theoretical}. Within this approach, ion hops can nonetheless exhibit correlations due to the geometry or energy disorder of the host framework \cite{Schrøder.2000.scaling, Mehrer.2007.diffusion, Dyre.2009.fundamental}. 

The same assumptions inform the interpretation of experimental probes of ion transport such as a.c. conductivity spectroscopy, NMR relaxation, and neutron scattering \cite{Gao.2020.classical, Vargas-Barbosa.2020.dynamic, Dyre.2009.fundamental}, as well as computational analyses \cite{DeKlerk.2018.analysis, Lavrinenko.2024.optimizing}. For example, both the Chudley-Elliott and Singwi-Sjölander models, developed on data from liquids \cite{Chudley.1961.neutron, Rahman.1962.stochastic} and used to interpret inelastic neutron scattering probes of solid-state ion transport \cite{Gao.2020.classical}, assume that ions hop via memory-free Markovian random walks with exponentially distributed residence times. 
If these assumptions fail, then analyses relying on them produce erroneous hop rates, activations, structure-property relations, or design criteria. 

Correlations and interactions between mobile particles have been studied in ion-conducting glasses \cite{Angell.1990.dynamic, Funke.1993.jump, Funke.2005.concept, Habasaki.2017.dynamics} and more broadly glass-forming fluids \cite{Lunkenheimer.2000.glassy, Berthier.2011.theoretical}.
This field emphasizes collective dynamics of mobile ions and their signatures in experimental probes such as NMR and conductivity spectroscopy \cite{Habasaki.2017.dynamics}. The response of a concentrated ``matrix" of mobile ions following an ion's hop, which serves as an excitation, helps to decide its outcome: either reverse or re-equilibrate in the new site \cite{Funke.1993.jump, Funke.2005.concept}. In other words, interactions between the mobile ions themselves provide a source of hopping correlations. 
In supercooled liquids, correlation functions describing relaxation commonly take a stretched exponential form, $\exp{\left[-(t/\tau)^\beta \right]}$ where the stretching exponent $\beta < 1$ decreases on cooling \cite{Williams.1970.nonsymmetrical, Bohmer.1993.nonexponential, Ediger.1996.supercooled} and determines the distribution's mean together with the ``lifetime" $\tau$. Because such correlation functions and their experimental probes aggregate over local environments, these ideas have not commonly entered descriptor-based design of modern ion conductors, which continues to focus on the host framework.
Nonetheless, collective relaxation is consistent with commonplace dispersion in conductivity spectra \cite{Habasaki.2017.dynamics}, and string-like collective motion \cite{Donati.1998.stringlike} has been considered beneficial to superionic diffusion \cite{Annamareddy.2017.low, Zhang.2019.superionic}, even though closed strings can cancel hop contributions to conduction \cite{Morgan.2021.mechanistic, Burbano.2016.sparse}. 

\begin{figure}[htbp]
    \centering
    \includegraphics[width=0.99\linewidth]{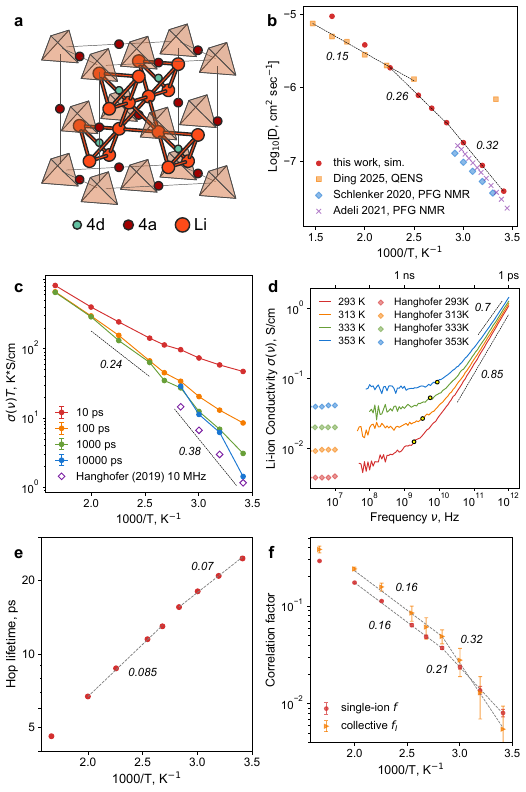}
    \caption{MLIP simulation of transport in \ce{Li6PS5Cl}. (a) structure schematic showing coarse-grained Li-ion hop pathways belonging to 4d and 4a cages, and \ce{PS4} groups rendered as polyhedra. Activations of (b) the tracer diffusion coefficient, (c) ionic conductivities, (d) spectra of the a.c. ionic conductivity, (e) overall hopping lifetimes, (f) correlation factors. Literature comparisons are Refs \cite{Hanghofer.2019.substitutional, Ding.2025.liquid, Schlenker.2020.structure, Adeli.2021.influence}. Since mean-squared displacements are not fully linear with timescale $t$ near room temperature (e.g., $t^{0.80}$ at \qty{293}{K} from a tenfold split of a 200-ns trajectory), we overestimate diffusivity and conductivity near room temperature (\supp). The yellow dots in (d) mark the first moment of the residence-time distribution for non-returning hops.}
    \label{fig:conductivity}
\end{figure}

With modern machine learning interatomic potentials (MLIPs) enabling sufficiently large simulations to track the motion of every ion on the timescales of experimental probes, we can verify the underlying assumptions of common transport models with all-atom resolution and resolve local contributions to transport. For example, we reproduced multiple dispersion regimes of a.c. conductivity in the classical $\beta$- and $\beta^{\prime\prime}$-alumina ion conductor families but found power-law rather than Poisson ion-hop lifetime statistics \cite{Poletayev.2022.defect}; these represent an immediate departure from Markovian dynamics. 
Here we report MLIP molecular dynamics (MD) of lithium-ion transport in \ce{Li6PS5Cl}, an archetypal argyrodite ion conductor and a modern solid electrolyte for all-solid-state batteries \cite{Deiseroth2008LiMobility, Yu.2021.recent, Zhou.2021.innovative}. Despite lithium ions hopping along a well-defined network of cages (Figure~\ref{fig:conductivity}a), no singular type of hop limits overall transport: the activation energies obtained from counting individual hops are well below those for diffusion and conduction. In aggregate, correlations between hops provide most of the Arrhenius activations for transport and all of the increase in these activations upon cooling below \qty{353}{K} to room temperature. Memory-free models fail to describe lithium-ion hopping dynamics: hop residence times are not exponentially distributed, and most hops rapidly reverse. The minority non-returning hops, which contribute to transport, have statistics described by stretched exponentials, as for relaxations in supercooled fluids. The mean of this distribution approximates the onset of Jonscher dispersion \cite{Jonscher.1977.universal} in the ionic conductivity spectra. 
Multiple lines of evidence suggest that interactions between the mobile lithium ions themselves contribute to correlated hopping; as in a supercooled fluid, collective relaxation rather than the host's static energy landscape alone defines the activation of transport.

Long-range ion translation paths show that Cl-rich locations most effectively facilitate macroscopic transport despite hosting fewer total hops. By contrast, transport across S-rich locations is slower because of a higher prevalence of loops and closed-string motions around S cages despite more frequent overall hopping. The closed strings become more likely on cooling past \qty{353}{K}, which accounts for the increased activation energy for conductivity at room temperature. 
Overall, for superionic conductors with concentrated mobile ions, the non-returning hop is the natural unit for describing transport. The value of local environments for transport is better evaluated by their contribution to long-range paths rather than by their host-defined barrier heights. 

\section*{Hopping is predictably non-random}

We have trained a high-accuracy MLIP for \ce{Li6PS5Cl} (see \supp~for structural and phononic benchmarks). Our simulations directly reproduce experimental diffusion and conduction rates, including at room temperature, with the minimal extrapolation of one decade in timescale  (Figure~\ref{fig:conductivity}). GHz-frequency a.c. conductivity exhibits Jonscher dispersion \cite{Jonscher.1977.universal} with power-law exponents between 0.7 and 0.85, as in many other ion conductors \cite{Habasaki.2017.dynamics}. The simulations suggest changes of \qty{0.06}{eV} and \qty{0.14}{eV} in the Arrhenius activations of diffusivity and conductivity, respectively, around \qty{353}{K}. We explain this unusual increase in the Haven ratio ($H_R$) upon cooling below.
    
The changes in the Arrhenius activations suggest deviations from random ion hopping, which were qualitatively explored for elevated temperatures in a percolation framework \cite{Morgan.2021.mechanistic}, but have not yet been quantified or seen experimental validation. To pinpoint the origins of these changes, we first dis-aggregate activations into those of hopping rates themselves and correlation factors (single-ion \scf~and collective \ccf). We parse simulation trajectories to isolate hopping steps (Methods), with all lithium ion locations assigned to their closest cage-center anions X,Y and represented by pairs (X$_{4a}$, Y$_{4d}$). This way, hops commonly termed ``intercage" switch the 4d anion, and hops commonly termed ``intracage" switch the 4a anion. 
While both types are necessary for long-range transport, the ``intercage" have long been assumed to act as the rate-limiting step for it \cite{Rayavarapu.2012.variation, Ding.2025.liquid, DeKlerk.2016.diffusion}. 
We denote ``intercage" and ``intracage" hops as Y$_{4d}$-X$_{4a}$-Z$_{4d}$ and X$_{4a}$-Y$_{4d}$-W$_{4a}$, respectively, below, with W,X,Y,Z $\in$ \{S, Cl\}. It is also useful to denote hops by the cage-center anion they orbit, i.e., ``around X$_{4a}$" and ``around Y$_{4d}$", respectively.

At this level of discretization, the activation of overall hopping lifetimes is 0.07-\SI{0.08}{eV}, which is much smaller than the activations for diffusion and conduction (Figure~\ref{fig:conductivity}e) and lacks significant non-Arrhenius behaviour to match those in diffusivity or conductivity. Instead, the correlation factors \scf~and \ccf, are both activated more strongly and exhibit changes in activation near simulated \SI{353}{K}, with stronger activation near room temperatures (Figure~\ref{fig:conductivity}f). The sums of hopping lifetime activation with those of the relevant correlation factors (\scf~for diffusion and \ccf~for conduction) yield correct overall activations within about \SI{20}{meV}.  

This suggests that correlations, as represented by \scf~and \ccf, appear to both contribute the overwhelming majority of the Arrhenius activation for Li-ion transport and to be responsible for the changes in Arrhenius activations. While a memory-free model with disorder can produce a temperature-dependent \scf~\cite{Dyre.2009.fundamental}, the simulated Haven ratio, $H_R \equiv f/f_I$, suggests further correlations between distinct mobile ions. $H_R$ is above unity near room temperature but decreases with heating before plateauing. The dominance of \scf~and \ccf~in the overall activation energies suggests that correlations between hops rather than barriers set by the Li-lattice interactions set the activation energy for transport, even though host-defined barriers are widely assumed to determine it within solid-state ionics and underpin structure-property relationships. 

\begin{figure}[htbp]
    \centering
    \includegraphics[width=0.99\linewidth]{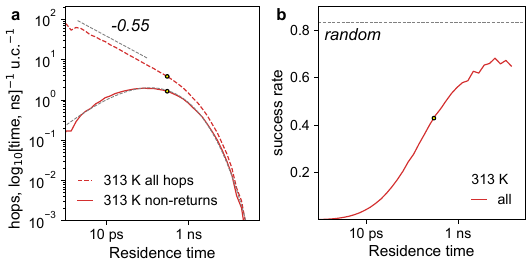}
    \caption{Non-randomness in hopping statistics at \qty{313}{K}. (a) Distributions of hopping residence times, versus log time: all hops (red, dashed) and hops that do not immediately return to their original site (red, solid). An approximate power law $t^{-0.55}$ for short times is noted as a guide for the all-hops curve. A stretched-exponential approximation with stretching exponent $\beta=0.29$ defined by the moments of the distribution of non-returning hop residence times is also shown in grey. Importantly, the stretching exponent $\beta$ is not a free fitting parameter. (b) Success rate for hopping, i.e., the probability that a given hop does not immediately return to its origin, increases with the residence time, but does not reach the random value of 5/6 at \qty{313}{K} (see Figure~\ref{fig:conductivity}a for the topology of the hopping network). The first moment of the distribution of non-returning hop residence times is marked with a yellow dot on all curves.}
    \label{fig:nonrandom}
\end{figure}

This aggregate-level evidence compels us to re-examine the degree to which Li-ion hopping in \ce{Li6PS5Cl} is random, and to find the origin of the apparent strong correlations. The two main metrics quantifying randomness in hopping are distributions of residence times and correlations between the directions of successive hops. 
Hopping in \ce{Li6PS5Cl} at \qty{313}{K} appears non-random in both of them (Figure~\ref{fig:nonrandom}). The distributions of residence times versus log-time are power-law distributed with exponent $\approx -0.55$ for short times (Figure~\ref{fig:nonrandom}a). But the first moment for a power-law distribution does not converge until the exponent drops below $-1$, which necessitates long sampling even for large simulations, or else transport coefficients will be overestimated. 
A power-law distribution is also automatically not memory-free, since it requires temporal information to predict the remaining residence time, i.e., when a next hop will take place \cite{Klafter.2011.first}. 

Similarly, the success rate for a hop, that is, the probability that it does not immediately hop back, increases with residence times (Figure~\ref{fig:nonrandom}b). The relative directions of consecutive hops depend strongly on their residence times: the slowest hops are most likely to be random, while the fastest are most likely to immediately return, which cancels their contribution to long-range transport. This relationship validates models of mismatch and relaxation in ion transport \cite{Funke.2005.concept}, but contradicts simpler random-walk models.

The distribution of residence times for hops that do not immediately return to their site of origin takes a stretched-exponential form, with first moment \qty{299}{ps} at \qty{313}{K} and the stretching exponent $\beta$ defined by its first two moments without fitting the sampled distribution (Figure~\ref{fig:nonrandom}a). The stretched-exponential form persists at all simulated temperatures, with $\beta$ increasing from 0.25 at \qty{293}{K} to 0.88 at \qty{600}{K} (\supp) but not reaching unity for a memory-free exponential even at \qty{600}{K}. Dis-aggregating the stretched-exponential distributions into 16 location-specific ones, 8 intercage and 8 intracage, corresponding to local arrangements of cage-center anions, yields stretching exponents in the range of 0.29-0.41 at \qty{313}{K}, with a minority of distributions multimodal (\supp) and none close to exponential. This decomposition verifies that the overall distribution does not arise from superimposed exponentials.

The first moment of non-returning hop residence times (Figure~\ref{fig:nonrandom}, yellow dot) serves as the threshold after which the distribution of all hopping residence times tails off; this holds at all simulated temperatures. This link between a property of \textit{non-returning} hop lifetimes and a change in the shape of the distribution of \textit{all} hop lifetimes establishes the manybody nature of ion transport in \ce{Li6PS5Cl}: the outcome of any given hop depends on the collection of all hops. The same first moment approximates the frequency onset of Jonscher dispersive conductivity (also yellow dots in Figure~\ref{fig:conductivity}d), commonly taken as an average hopping rate \cite{Vargas-Barbosa.2020.dynamic}. Additional low-frequency dispersion may be possible below \qty{300}{K}, similar to that measured in \ce{Li6PS5Cl} below \qty{200}{K} \cite{Hanghofer.2019.substitutional}.

Our simulation is broadly consistent with Funke's picture of collective relaxation being necessary for ion transport. However, the ``matrix" of mobile ions relaxes via non-returning hops, and not cage rearrangements, which pre-suppose an absence of further hops. The outcome of any hop as an excitation depends on this collective response. The relation between a hop's residence time and this collective timescale determines the hop's success rate (Figure~\ref{fig:nonrandom}b). In correspondence to $\alpha$-relaxation in glasses or supercooled fluids \cite{Lunkenheimer.2000.glassy}, the productive event is therefore the non-returning hop. Returning hops do not contribute to relaxation or transport, and traditional hops should be thought of as ``attempts," on their own insufficient for transport unless additional neighbouring non-returning hops ``commit" the move on an ensemble-average timescale. This holds even though these hopping attempts cross site boundaries on our coarse-grained lattice (Figure~\ref{fig:conductivity}a) for extended lengths of time before returning.  

We need new structure-property relations or design rules in this new formalism. In the next sections we explain the non-Arrhenius behaviour of \scf ~and \ccf, and offer intuition into material design for improving transport.

\section*{Contributions to long-range transport vary with cage anions}

\begin{figure}[htbp]
    \centering
    \includegraphics[width=0.99\linewidth]{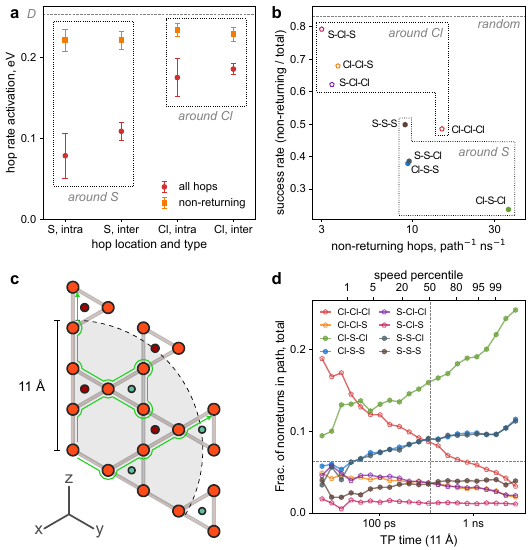}
    \caption{Building up long-range transport. (a) Activation energies for all hops (red, squares) and non-returning hops (orange, circles) aggregated by inter-/intracage and which cage anion the hop orbits (S or Cl). Each symbol is the average of four locations, with the st. dev. as error bars. The grey dashed line denotes the activation energy for the overall diffusivity, $D$, as in Figure~\ref{fig:conductivity}b. (b) Location-specific hop success rates versus absolute per-path rates of non-returning intercage hops at \qty{500}{K} for all eight possible locations (denoted by colour). Locations are labelled directly, and grouped by the cage anion: around S (filled, hexagon) or around Cl (empty, pentagon). (c) Schematic of two translation paths (light green) of length at least \qty{11}{\angstrom}: with and without loops. Other colours are as in Figure~\ref{fig:conductivity}a. For simplicity, a two-dimensional slice in the [111] plane is shown, and there-and-back hopping is omitted. (d) Prevalence of intercage hops in translation paths at \qty{500}{K} by their location, for all locations, versus the translation-path time duration (``TP time"). Colours and symbols are as in (b). The vertical dashed line denotes the median TP time, and the horizontal dashed line denotes the average prevalence of a hopping location (1 in 16). The equivalent plots for \qty{313}{K} and intracage hops at both temperatures are in the \supp.} 
    \label{fig:long-range}
\end{figure}

We extract activation energies for all hopping rates at the 16 distinct chemical locations in the material by directly counting all the hops.
The location-resolved activations are \qtyrange{50}{200}{meV} in the high-temperature regime above \qty{353}{K} (Figure~\ref{fig:long-range}a, red), much lower than the activation for overall diffusion; the same holds near room temperature (\supp).
Furthermore, the range of activations is nearly equal across intercage and intracage hops, with local cage-anion chemistry influencing the activation more strongly than the inter-intra distinction.
Coarse-graining further, the activation energies for non-returning hops are \qtyrange{190}{240}{meV} in the high-temperature regime (Figure~\ref{fig:long-range}a, orange), with the dispersion much lower and again not due to the inter/intracage distinction.
Both features are consistent with the collective picture of transport arising from residence-time statistics (Figure~\ref{fig:nonrandom}).
Further recursively removing all pairs of there-and-back hops from the trajectories until only non-returning hops remain (Methods) finally yields a match to the full activation energies for diffusion (\supp).
However, those activations are location-independent, with chemical information lost to coarse-graining.
Our results contradict conventional analyses of transport in the argyrodites, which assume that intercage hops are rate-limiting in long-range ion conduction \cite{Rayavarapu.2012.variation, Ding.2025.liquid, DeKlerk.2016.diffusion}. 

The discrepancy between all-hop activations and non-returning hop activations is largest for hops around sulphur cage centers (Figure~\ref{fig:long-range}a), which implies a disproportionate share of there-and-back hopping around sulphur centers. Success rates (probabilities that a hop is non-returning) are indeed lower for hops around sulphur than around chlorides (Figure~\ref{fig:long-range}b), consistent with a locally larger disconnect between the excitations provided by initial hops and the collective relaxation that commits them to be non-returning. More surprisingly, there are in absolute terms more non-returning hops around sulphur centers, especially Cl-S-Cl, in absolute terms. With more hopping around them, it would be reasonable to guess that S-rich regions should show faster long-range transport than Cl-rich regions, but the opposite is true.

The persistent heterogeneity even upon coarse-graining and the lack of an identifiable rate-limiting step by activation energy motivate a different strategy to identify key contributors to long-range transport. To do so, we assemble multi-hop paths of length over \qty{11}{\angstrom}, which we term ``translation paths" by loose analogy with transition paths for chemical reactions \cite{Bolhuis.2002.throwing}, and illustrated in Figure~\ref{fig:long-range}c. Based on either raw hop counts or non-returning hop counts, we would expect transport to be dominated by around-S hopping. Figure~\ref{fig:long-range}d shows the prevalence of non-returning intercage hops by location in the sampled translation paths at \qty{500}{K}, resolved by the time duration of each path (intracage in the \supp). Around-S hopping such as Cl-S-Cl and Cl-S-S/S-S-Cl dominates the slower paths. With the distribution's mean time longer than the median, and around-S hopping dominating the slower wing of the distribution, we conclude that around-S hopping sets the overall diffusion rate, recovering earlier computational results \cite{Morgan.2021.mechanistic, Lee.2024.localization}. However, these environments comprise the slow end of the distribution for long-range transport, not the fast one. All-Cl locations are over-represented in the faster paths, and the fastest translation paths are richest in Cl. This is despite there being fewer around-Cl non-returning hops across the board, but consistent with the empirical effectiveness of Cl-rich compositions in improving conductivity \cite{Adeli.2021.influence, Feng.2020.enhanced, Gautam.2021.lithium, Wang.2024.liquid}. 

Loops offer an explanation. Translation paths can include loops, illustrated in Figure~\ref{fig:long-range}c, which occur overwhelmingly around sulphur cages, explaining the larger absolute rates in Figure~\ref{fig:long-range}b. The increased tortuosity of hopping around sulphur cages is responsible for up to half of the translation-path time durations in the slowest wing of the overall distribution (\supp). Lithium-ion paths through Cl-rich regions are faster because they are straighter. Structurally, center-Li distances are nearly identical for all cages, but there are more Li coordinating S centers (\supp). We conclude that the increased prevalence of loops around S cages and relative slowness of transport in S-rich regions, despite abundant hopping there, arises from Li-Li interactions and increased local density of Li, not from Li-host interactions. These trends hold across all temperatures (\supp).
Loops within one ion's trajectory, which occur in S-rich regions, depress \scf, so we correlate the activation of \scf~with dynamics in S-rich regions. 

\section*{Poor coupling across environments depresses \ccf~for conductivity}

To explain the additional, stronger activation of \ccf~near room temperature (Figure~\ref{fig:conductivity}f), we examine collective motions of ions, termed ``strings" \cite{Donati.1998.stringlike}, to identify where such motions occur and how effectively they contribute to conduction. While such collective string-like motions are seen as beneficial to transport, if ions follow each other along a closed loop, the net displacement of charge is nearly zero. In that case, the string contributes nothing to conduction, depresses \ccf~\cite{Morgan.2021.mechanistic, Burbano.2016.sparse}, and raises $H_R$. 

\begin{figure}[htbp]
    \centering
    \includegraphics[width=0.66\linewidth]{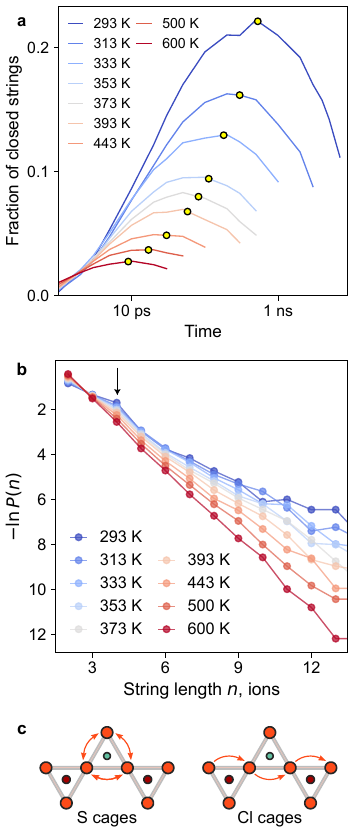}
    \caption{Li-ion motion via strings in \ce{Li6PS5Cl}. (a) The fraction of closed strings at \qtyrange{293}{600}{K}, computed for string-ion displacements under \qty{5}{\angstrom}. Yellow dots denote the first moments of the non-returning hop residence times at each temperature, matching the time interval with the most closed strings. (b) String length distributions at the intervals corresponding to average non-returning hop residence times at each temperature (denoted by yellow dots in (a)). The black arrow at length 4 highlights the strongest deviation from geometric distribution shapes. (c) Schematic contributions to long-range transport at sulphur- and chloride-centred cages: ineffective at S despite many hops and effective at Cl despite fewer hops.} 
    \label{fig:strings}
\end{figure}

String-like motions must be analysed at the timescale of dynamic heterogeneity for each temperature. The fraction of closed strings in \ce{Li6PS5Cl} peaks near the mean non-returning hop residence times at every temperature (Figure~\ref{fig:strings}a), confirming that as the relevant timescale for analyses. Below, all string statistics refer to this timescale. With heating, the fraction of closed strings decreases, from 16\% closed at \qty{313}{K} to 4\% closed at \qty{500}{K}, driven by two factors. First, as in glass-formers, strings shorten on heating. Second, most closed strings are those circling cage anions, and fewer strings orbit singular cages with heating. Strings are shorter and straighter with heating, both of which make strings more likely to be open.

The distributions of string lengths approach geometric upon heating, without significant features by \qty{500}{K} (Figure~\ref{fig:strings}b), as investigated before \cite{Morgan.2021.mechanistic} and consistent with simpler glass-formers \cite{Donati.1998.stringlike, Berthier.2011.theoretical, Starr.2013.relationship}. However, towards room temperature four-ion strings are over-represented (arrow in Figure~\ref{fig:strings}b), like in the ordered argyrodites of poor conductivity \cite{Morgan.2021.mechanistic}. This match suggests poor coupling between string motions and long-range transport as a possible origin for the low \ccf~and elevated $H_R$ at room temperature. 

As in the ordered argyrodites, most closed strings orbit single 4a- or 4d-centered cages. At \qty{313}{K}, among strings that orbit a cage, 92\% do so around a sulphur, and 94\% of closed strings orbit a sulphur. Furthermore, when an ion's displacement within a string maps onto a hop, ions in strings orbiting sulphurs are more likely to be in closed strings: 19\% closed versus 7\% among strings orbiting a chloride. Ions hopping from Cl-S-Cl locations are the most likely to be found in closed strings (24\%). 
We conclude sulphur-centered cages promote string dynamics, and especially closed strings, consistent with the prevalence of loops in sulphur-rich long-range ion paths. For example, the hop sequence Cl-S-Cl, Cl-S-S, and S-S-Cl can situate around a common sulphur cage centre.
These statistics explain why sulphur cages carry more non-returning hops despite being slower for long-range paths (Figure~\ref{fig:long-range}b vs Figure~\ref{fig:long-range}c). The loops and closed strings, useless to long-range conduction, are signatures of poor coupling of the most prevalent ``excitations" at sulphur-centre locations such as Cl-S-Cl to others.
This bottleneck nullifies the most excitable Cl-S-Cl locations and reduces conductivity towards room temperature by depressing \ccf. On heating from room temperature, the progressively decreasing prevalence of loops and closed strings around sulphurs explains the additional Arrhenius activation of transport and decrease of $H_R$ with heating. 

Further corroboration of the rate-setting role of sulphur-centred locations comes from experiment. The activation of \scf~and \ccf~changes between \qtyrange{350}{400}{K} (Figure~\ref{fig:conductivity}f). A trackable fingerprint of these locations is a temperature dependence of the inelastic scattering signature of Li ions within S cages, which comes near \qty{60}{meV} (\supp). This feature in inelastic neutron scattering slowly decreases upon heating to these temperatures \cite{Ding.2025.liquid}, consistent with effective involvement of these locations in transport only above \qtyrange{350}{400}{K}. Once sulphur-centered environments are contributing as effectively as possible (high-temperature regime), the activation energies of \scf~and \ccf~decrease. In the high-temperature regime, overall transport becomes more homogeneous, with the dynamic heterogeneity, represented by strings, decreasing. $H_R < 1$ is typically interpreted as correlated transport, i.e., several ions moving together. Here, decreasing $H_R$ is instead due to transport becoming more homogeneous across distinct local environments. In other words, homogenization getters closed strings, which otherwise raise $H_R$.

\section*{Conclusions and outlook}

Here we have introduced new analyses of Li-ion dynamics in an archetypal fast-ion conductor, the argyrodite \ce{Li6PS5Cl}. Lithium-ion hops are a far cry from Poisson-distributed, and most of them immediately reverse. 
Importantly, non-returning hop statistics are key to predicting the outcomes of \textit{any} hops, which makes the non-returning ones the natural unit for analysing ion transport. Their stretched-exponential lifetime distributions make a bridge from molecular dynamics to structural relaxations and macroscopically derived models. Here, at \qty{313}{K} and above, the first moment of non-returning hop residence times approximates both the onset of the Jonscher dispersion in a.c. conductivity (Figure~\ref{fig:conductivity}d) and the timescale of dynamic heterogeneity (Figure~\ref{fig:strings}a). This is distinct from the commonly taken ``average hop rate" as it does not make assumptions about an effective density of mobile ions at that timescale \cite{Vargas-Barbosa.2020.dynamic, Dyre.2009.fundamental}. Clearly all lithium ions in \ce{Li6PS5Cl} are mobile. 

The hopping statistics in \ce{Li6PS5Cl} invite parallels to supercooled fluids: the stretching exponent decreases and strings lengthen with cooling as in glass formers. Multiple strands of evidence point to the interactions between the mobile lithium ions themselves as strong contributors to correlated hopping and overall activation: (1) non-returning hops have activations close to that of overall diffusion, uniformly across all local environments; (2) hopping success rates rise with waiting times, also across all local environments; (3) location-resolved waiting time distributions are also non-exponential; (4) the Haven ratio increases above unity on cooling. In absence of slow host motions \cite{Ding.2025.liquid}, this is consistent with a collective relaxation defining the activation energies as in a supercooled fluid. Nonetheless, the correspondence remains imperfect since we do not see a Vogel-Fulcher-Tammann activation, and the Haven ratio surpassing unity on cooling has no counterpart in simple fluids. 

We recover and explain the obvious benefit of Cl doping: all-Cl paths compose the fastest long-range translation paths taken by lithium ions (Figure~\ref{fig:long-range}). These locations are already the fastest pathways in \ce{Li6PS5Cl}. Naturally, increasing their relative content should accelerate transport, and Cl doping increases their prevalence. Importantly, this result arises from dynamics at the level of several consecutive ion hops rather than from the properties of singular hops, which have been the focus of literature. Long-range ion translation paths in Cl-rich regions are both fast and straight. By contrast, hops in S-rich regions, which are most numerous and least activated before accounting for correlations, couple poorly to long-range transport because they form loops and closed strings near room temperature. This behaviour is similar to argyrodites with order among cage-center anions \cite{Morgan.2021.mechanistic}. The coupling of S-rich locations to long-range transport improves with heating, and is the origin of variation in correlation factors and non-Arrhenius behaviour in \ce{Li6PS5Cl}. Decreasing $H_R$ on heating is due to more uniform transport dynamics with fewer closed strings rather than to more ions hopping collectively. A more homogeneous local energy or lithium density landscape would disfavour loops and closed-string collective motions and improve transport.

Our results inform atomistically precise interpretation of experimental probes and further computational analyses. For one, the significance of the non-returning hops and their stretched-exponential lifetime distributions is not yet captured in such analyses. Models that assume atom-level random-walk hopping do not accurately represent transport in \ce{Li6PS5Cl} and are likely similarly flawed for other modern conductors with concentrated carriers and distinct crystallographic sites. The presence of conductivity dispersion, following Funke \cite{Funke.2005.concept}, can serve as a check for such correlations. 

Our simulations suggest making local environments in ion conductors more homogeneous to reduce fluctuations in local ion densities and hop rates and avoid closed loops for mobile-ion motion. More broadly, our results suggest judging local environments by how well hops through them contribute to long-range paths rather than by high raw hop counts or low host-defined hop barriers. Computational screening based on singular migration barriers may rank materials incorrectly. Tuning mobile-mobile correlations, such as via local density or homogeneity, may prove more useful to the development of future fast ion conductors than optmising static hopping barriers.

\section*{Methods}

\subsection*{DFT data and MLIP training}

The training dataset for MLIP potentials was collected from ab initio molecular dynamics (AIMD) with enhanced sampling. Compositions in the range \ce{Li_{7-x}PS_{6-x}Cl_x} for $x \in[0,2]$ were used, with three orderings of cage-center anions for the \ce{Li6PS5Cl} composition. Isobaric-ensemble (NPT) simulations used enhanced sampling of lattice dimensions, and isovolumetric-ensemble (NVT) simulations at 0\% and $\pm3\%$ strain versus relaxed structures \cite{Qi.2021.bridging} used enhanced sampling of a Li-Li distance. AIMD were run using the projector augmented wave method in VASP \cite{Kresse.1994.vasp, Kresse.1996.paw, Blochl.1994.projected} between \qtyrange{1200}{100}{K} with the metadynamics bias accumulating over successive runs using the SCAN exchange-correlation functional \cite{Sun.2015.strongly} with the revised Vydrov-van Voorhis non-local dispersion correction \cite{Sabatini.2013.nonlocal, Peng.2016.versatile}, energy cutoff \qty{600}{eV} and k-point spacing \qty{0.25}{\angstrom^{-1}}. This yielded a training dataset of 38631 frames. 

The production MLIP was trained with nequip 0.6.0 \cite{Batzner.2022.nequip}, allegro 0.2.0 \cite{Musaelian.2023.allegro}, and e3nn 0.5.1 \cite{Geiger.2022.e3nn} with radial cutoff \qty{5}{\angstrom} and three hidden layers of dimensions 64, 128, and 256. For tensorial features, $\ell_{max}=1$ and dimension 32 were used. The training configuration files, training data, and trained potentials are included with the manuscript. 

The MLIP reproduces the room-temperature experimental lattice constant to within \qty{0.01}{\angstrom} and the known Raman-active vibrational frequencies to within \qtyrange{1}{2}{meV}. Additional benchmarks of the MLIP against the experimental static and vibrational structure of \ce{Li6PS5Cl} are included in the \supp, together with comparisons to other functionals.

\subsection*{Production MD simulations}

Production MLIP MD trajectories were generated in LAMMPS \cite{Thompson.2022.LAMMPS} in the NPT ensemble at each temperature. Simulations at or above \qty{373}{K} used 2-fs timesteps. Simulations at or below \qty{353}{K} used 5-fs timesteps, which remain much shorter than the required sampling rate for the fastest vibration in the material (\qty{70}{meV} energy and period roughly \qty{60}{fs}). The duration of each production simulation is ten times longer than the plotted length of the averaged mean-square displacement plots (\supp). The a.c. conductivity was calculated as in our earlier work \cite{Poletayev.2022.defect} directly from the mean-square displacements of the center of mass of the mobile ions in the frame of reference of the host lattice. 

\subsection*{Hopping analyses}

Two overlapping Voronoi tessellations were calculated for lithium positions: one with anions in the Wyckoff 4d sites as centers, and a second with anions in the Wyckoff 4a sites as centers, treating them as equivalent, similar to the parent \ce{MgCu2} structure of the argyrodite. At any point in the trajectory, the position of every lithium ion is characterised by it belonging to a 4d-centered Voronoi volume, and to a 4a-centered Voronoi volume. A lithium ion switching between two 4d-centered volumes would constitute an intercage hop, and a similar switch between 4a-centered volumes constitutes an intracage hop. To eliminate spurious short-residence hopping events arising from boundary re-crossings, such as would be possible from an ion residing in a tetrahedral T4 site that straddles the boundary between multiple 4d-centered Voronoi volumes, hopping events were milestoned. A hopping event was only recorded if the lithium ion approached the relevant new cage center (either 4a or 4d) closer than \SI{2.8}{\angstrom} \cite{Zendejas.1990.conduction, Hartich.2023.violation}, with the threshold selected based on the predominant lithium-center distance being about \qty{2.5}{\angstrom} for either type of cage. For comparison, the distance between 4d sites and T4 sites is about \qty{4.0}{\angstrom}. As such, this approach to recording hops is agnostic to any specific paths that the ions might take, is robust to small-amplitude fluctuations, and focuses on long-range transport. Across simulated temperatures of \qtyrange{293}{600}{K}, the numbers of hopping events (intercage and intracage together) were between 2.48 million and 6.47 million.

Each hopping event has a timestamp, source site and a destination site, with the subsequent site also known except for the last hop in a trajectory. Residence times are differences between consecutive timestamps. Based on this information, pairs of there-and-back hopping events are recursively pruned from the trajectory until none remain, with the residence times recomputed for the pruned trajectories. Between simulated temperatures of \qtyrange{293}{600}{K}, the numbers of hopping events (intercage and intracage) remaining after this procedure were between 25.8 thousand at \qty{293}{K} and 553 thousand at \qty{600}{K}. 

Since the first two moments of a stretched exponential function determine its stretching exponent, the stretching exponent was not used as a floating parameter for the fitting in Figure~\ref{fig:nonrandom}a in favour of the value calculated from the moments at all temperatures. 

\subsection*{Correlation factors}

The single-particle correlation factor, \textit{f}, was calculated from hopping sequences of all ions \cite{Morgan.2017.lattice, VanderVen.2001.first}, milestoned by distance of closest approach but before removing any there-and-back hopping:

\begin{equation}
    f=\frac{\sum_i \langle \Delta R^2_i\rangle}{Na^2}
\end{equation}

where the index $i$ runs over mobile ions, $\Delta R_i$ is the displacement of the i'th ion, coarse-grained by the hopping analysis, $N$ the total number of hops in the simulation for all ions, and $a$ the hop length. For averaging, sequences of hops from MD trajectories were split by time into 10 sequential independent chunks, and the uncertainty in \textit{f} was calculated as the standard deviation across these chunks.

The collective correlation factor, \ccf, was calculated as the correlation of the center-of-mass displacement $\Delta R_\mathrm{CoM}$ of the mobile ions, which is the sum of all displacements of individual ions as a result of their translations via hopping. For computing its autocorrelation, $\Delta R_\mathrm{CoM}$ was aggregated every \qty{0.5}{ps} of an MD trajectory of length $L$ here, with \qty{0.5}{ps} estimating the fastest possible hopping residence times. The $t$-lag autocorrelation $C_\mathrm{CoM}(t)$ of $\Delta R_\mathrm{CoM}$ was computed over these 0.5-ps steps, indexed by $k$ along the trajectory:

\begin{equation}
    C_\mathrm{CoM}(t) = \sum_{k=0}^{L-t} \Delta R_\mathrm{CoM}(k+t) \cdot \Delta R_\mathrm{CoM} (k)
\end{equation}

The \ccf~is computed from $C_\mathrm{CoM}(t)$ up to a maximum timescale $t_{max}$:

\begin{equation}
    f_I(t_{max})=1+2\sum_t^{t_{max}}\frac{C_\mathrm{CoM}(t)}{C_\mathrm{CoM}(0)}
\end{equation}

The slow convergence of \ccf~with respect to $t_{max}$ (\supp) resembles that of the frequency dispersion of a.c. conductivity (Figure~\ref{fig:conductivity}). 
 
\subsection*{Translation paths}

To parse an ion's hopping trajectory into segments with displacement at least \qty{11}{\angstrom}, we tracked the cumulative displacements along the trajectory. Each segment was started on a non-returning hop, and ended on the first non-returning hop where the cumulative displacement from the start surpassed the threshold distance (\qty{11}{\angstrom} in the main text and up to \qty{25}{\angstrom} computed). These segments we termed "translation paths" of at least a threshold distance. For Figure~\ref{fig:long-range}d, we took only the non-returning hops in each translation path, and milestoned out all pairs of there-and-back hops as described above. To further exclude loops, for all sites visited multiple times within a translation path, the time between the first and last visit, i.e., a loop starting and ending on that site, was milestoned out. 

\subsection*{Strings}

Strings were counted following Ref \cite{Morgan.2021.mechanistic} and earlier literature \cite{Donati.1998.stringlike}. A pair of ions comprise a string over a time interval if one of the ions at the end of the time interval finds itself within a threshold distance (\qty{1}{\angstrom} here) of the other ion's initial position. Longer strings are assembled from two-ion strings until extension is no longer possible. The correspondence between string displacements and cage anions is calculated using the same Voronoi tessellations as used for parsing trajectories into hops.

\subsection*{Large Language Model Use}

A.D.P. has used the large language models Claude Sonnet 5/5.5 and Opus 5/5.5 (all Anthropic PBC) and their integrations with literature search tools via Undermind and GitHub to review literature, suggest most relevant citations, and integrate feedback from readers. The authors verified all AI-assisted outputs and take full responsibility for the content of the manuscript. 

\section*{Data availability}

Training data, MLIP training configurations, and trained MLIPs are available at \url{https://doi.org/10.5281/zenodo.18902498}.

\section*{Acknowledgements}

We gratefully acknowledge support from the Faraday Institution CATMAT project (\url{https://faraday.ac.uk}; FIRG016). B.J.M. acknowledges support from the Royal Society (URF/R/191006). A.D.P. acknowledges support from Schmidt Sciences, LLC, via the Eric and Wendy Schmidt AI in Science Fellowship. This work has used the Michael supercomputer (FIRG030). For AIMD simulations that yielded the training data, this work used the ARCHER2 UK National Supercomputing Service (https://www.archer2.ac.uk). For GPU time, we acknowledge the UK Materials and Molecular Modelling Hub for computational resources, MMM Hub, which is partially funded by EPSRC (EP/T022213, EP/W032260). Access to these supercomputing facilities was enabled through our membership in the UK's HEC Materials Chemistry Consortium (MCC), which is funded by EPSRC (EP/X035859). 

A.D.P. is grateful to Greg Rees, Sir Peter Bruce, Bart Payne, and Steve Martin for helpful discussions. We are further grateful to Ben Zelin and Andrew McCluskey for reading and feedback on the draft manuscript. The colour scheme in schematics is dedicated to the Utah desert and its rocks. 

\section*{Conflicts of interest}

The authors declare no competing interests.

\bibliography{library}

\end{document}

\title{Superionic lithium-ion transport in the argyrodite \ce{Li6PS5Cl} \\ resembles a supercooled fluid \\ Supplementary Information}

\author{Andrey D. Poletayev}
\email{andrey.poletayev@gmail.com}
\affiliation{Department of Materials, University of Oxford, Oxford, OX1 3PH, United Kingdom}
\affiliation{The Faraday Institution, Quad One, Harwell Science and Innovation Campus, Didcot, OX11 0RA, United Kingdom}
\affiliation{Department of Chemistry, Imperial College, London, W12 0BZ, United Kingdom}

\author{M. Saiful Islam}
\affiliation{Department of Materials, University of Oxford, Oxford, OX1 3PH, United Kingdom}
\affiliation{The Faraday Institution, Quad One, Harwell Science and Innovation Campus, Didcot, OX11 0RA, United Kingdom}

\author{Benjamin J. Morgan}
\email{b.j.morgan@bath.ac.uk}
\affiliation{The Faraday Institution, Quad One, Harwell Science and Innovation Campus, Didcot, OX11 0RA, United Kingdom}
\affiliation{Department of Chemistry, University of Bath, Claverton Down, Bath, BA2 7AY, United Kingdom}

\maketitle

\tableofcontents

\section{Our machine-learning interatomic potential reproduces experimental observables precisely}
\label{sec:benchmarks}

\begin{figure}[htbp]
    \centering
    \includegraphics[width=0.7\linewidth]{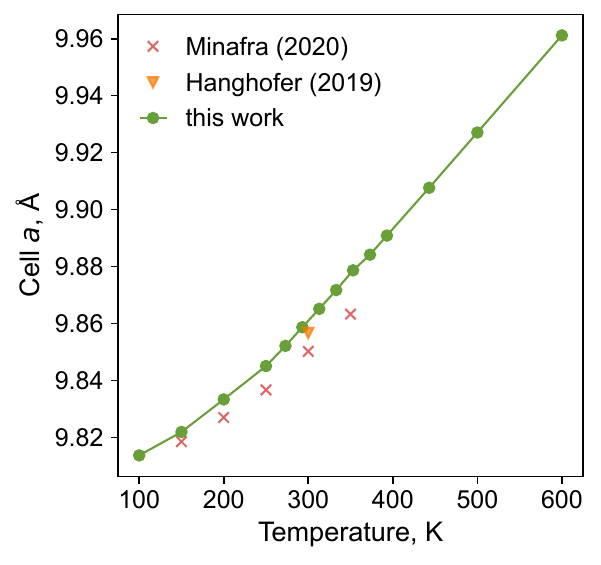}
    \caption{Comparison of the simulated lattice constant of \ce{Li6PS5Cl} with experimental literature across a range of temperatures \cite{Minafra.2020.local, Hanghofer.2019.substitutional}. The exact temperature of measurement was not noted in Ref.~\cite{Hanghofer.2019.substitutional}, and we assume it to be about 293-\SI{300}{K}.}
    \label{fig:lattice}
\end{figure}

\begin{figure}[htbp]
    \centering
    \includegraphics[width=0.7\linewidth]{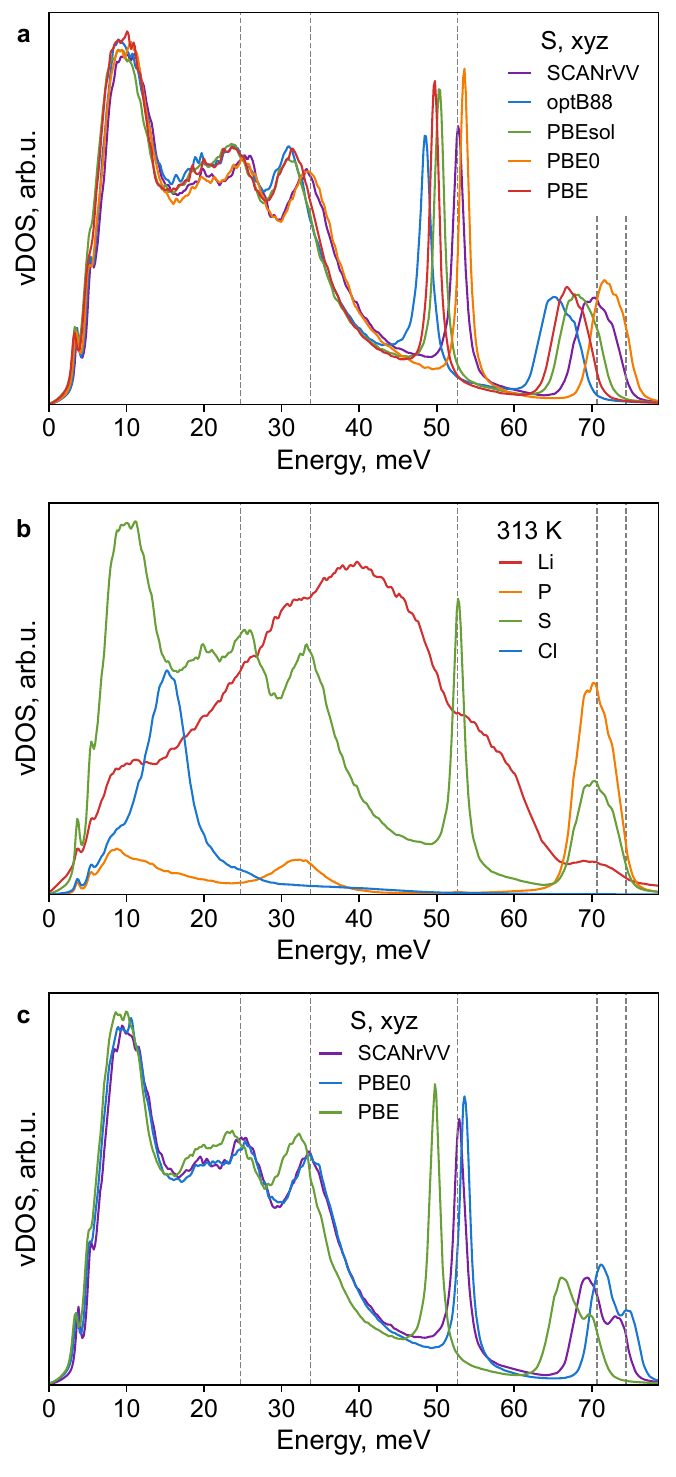}
    \caption{Vibrational density of states of \ce{Li6PS5Cl} with literature Raman resonances highlighted as vertical lines \cite{Sang.2017.evolution, Zhou.2020.observation}. (a) For S only, from MLIP simulations across five functionals with $l_{max}=1$. (b) using the SCAN+rVV10 DFT data for all elements and $l_{max}=1$, the model used throughout the main text. (c) for three functionals with $l_{max}=2$, showing improved resolution of the \ce{PS4} vibrations near \qty{70}{meV}.}
    \label{fig:vdos}
\end{figure}

Lattice constants from molecular dynamics simulations, conducted with the machine-learned interatomic potential (MLIP) trained on SCAN+rVV10 DFT data and used throughout the main text, in the isobaric (NPT) ensemble at zero external pressure reproduce experimental values to within 0.1\% near room temperature (Figure~\ref{fig:lattice}) \cite{Minafra.2020.local, Hanghofer.2019.substitutional}, with improving agreement towards cooling. The nonlinearity in the thermal expansion coefficient below room temperature is also correctly reproduced. The simulated lattice constant at \qty{313}{K} is \qty{9.865}{\angstrom}, similar to recent work employing SCAN \cite{Lee.2024.disorder}. Two other functionals were screened prior to selecting a model for long-duration simulations, optB88 and PBEsol \cite{Qi.2021.bridging}, which yielded \qty{9.932}{\angstrom} and \qty{9.860}{\angstrom} in similar isobaric MLIP molecular dynamics at \qty{313}{K}. However, both yielded vibrational densities significantly softer than known experimental Raman frequencies (Figure~\ref{fig:vdos}a) \cite{Sang.2017.evolution, Zhou.2020.observation} and were not used for production. This demonstrates that a precise reproduction of lattice constants is insufficient for an accurate representation of material properties relevant to ion transport. Two further potentials were trained on reduced-size datasets (about 5900 frames) recomputed from the original SCAN+rVV10 data with PBE and PBE0 following recent studies on this and similar materials \cite{Ding.2025.liquid, Gigli.2023.mechanism, Lee.2024.localization, Kim.2025.multifidelity}. PBE overestimates the lattice constant (\qty{10.022}{\angstrom} at \qty{313}{K}) and softens all vibrational structure by over 10\% versus experiment (Figure~\ref{fig:vdos}a). While PBE0 also overestimates the lattice constant (\qty{9.958}{\angstrom} at \qty{313}{K}) and conductivity, it yields a vibrational structure very similar to that of SCAN+rVV10 (Figure~\ref{fig:vdos}a). The conductivity simulated with PBE0 and PBE as the ground-truth DFT data is approximately 3 and 4 times higher than with SCAN+rVV10, respectively, further justifying our choice of the latter for large-scale simulation. 

Using the MLIP trained on SCAN+rVV10 DFT data, the simulated vibrational density of states reproduces known experimental Raman frequencies (Figure~\ref{fig:vdos}b) to within about \SI{1}{meV} (\SI{8}{cm}$^{-1}$), except the two highest-energy \ce{PS4} vibrations, which are still soft by about \SI{2}{meV}. In retrospect, MLIPs trained on higher body-order features ($l_{max}\geq2$) reproduce the relative spectral shapes of these high-frequency vibrations more precisely (Figure~\ref{fig:vdos}c), but were not adopted for the present work because of their lower inference speeds at the time the long-duration simulations were carried out, which was a crucial consideration for long simulations at and near room temperature. The plots in Figure~\ref{fig:vdos}c used the acceleration of higher-$l_{max}$ potentials in nequip 0.15.0 \cite{Tan.2025.nequip}, which became available after the main simulations presented in the main text were completed.

Overall, our machine-learning interatomic potential (MLIP) achieves a precise match to both macroscopic (see main text for benchmarks of diffusivity and conductivity) and microscopic observables of relevance to ion transport in \ce{Li6PS5Cl}. We leverage this precision below (Section~\ref{sec:s-cage_assign}) to further interpret experimental neutron scattering spectra.

For completeness, we include the prevalences of hop locations within our simulated structure in Table~\ref{tab:site_locations}. Since each hop between cages centered on 4d Wyckoff sites proceeds within one cage centered on a 4a site, and vice versa, all three are included in the description of locations, yielding 16 possible locations: 8 intercage and 8 intracage. 

\begin{table}
    \centering
    \caption{Prevalences of intercage and intracage pathways in the simulation boxes of size $3 \times 3 \times 3$ conventional unit cells containing 108 4d and 108 4a Wyckoff sites. The asymmetric locations such as the pair \sd-\sa-\cld~and \cld-\sa-\sd, are effectively counted twice.}
    \begin{tabular}{cccc}
        \toprule
        \multicolumn{2}{c}{intercage} & \multicolumn{2}{c}{intracage} \\
        \midrule
        \sd-\sa-\cld & 187 & \cla-\cld-\sa & 187 \\
        \cld-\sa-\sd & 187 & \sa-\cld-\cla & 187 \\
        \sd-\cla-\cld & 131 & \sa-\sd-\cla & 131 \\
        \cld-\cla-\sd & 131 & \cla-\sd-\sa & 131 \\
        \cld-\sa-\cld & 127 & \sa-\cld-\sa & 127 \\
        \cld-\cla-\cld & 92 & \sa-\sd-\sa & 92 \\
        \sd-\sa-\sd & 64 & \cla-\cld-\cla & 64 \\
        \sd-\cla-\sd & 47 & \cla-\sd-\cla & 47 \\
        \bottomrule
    \end{tabular}
    \label{tab:site_locations}
\end{table}

Recently, short-range ordering of 4d cage anions has been reported to have a negative effect on Li-ion conductivity in \ce{Li6PS5Cl} \cite{Payne.2025.multilength}, up to about a factor of two at room temperature. The short-range ordering is reported to consist of a planar ordering of alternating layers of S and Cl on 4d Wyckoff sites \cite{Payne.2025.multilength}. Our simulations do not reproduce this effect. This is likely in part due to paths containing hops between \sd~cages being a key part of long-range translation paths in our simulation. This benchmark represents a practical limit to the precision of our simulation. 

\section{Chemistry rather than crystallography sets cage coordination}

\begin{figure}[htbp]
    \centering
    \includegraphics[width=\linewidth]{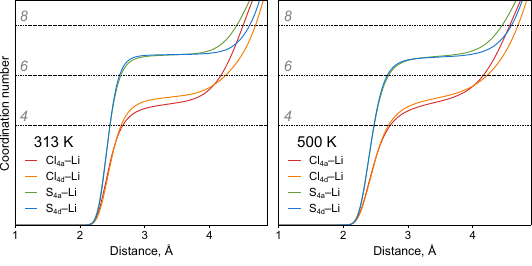}
    \caption{Coordination numbers of cage centers by lithium ions at \qty{313}{K} (left) and at \qty{500}{K} (right). The S-centric and Cl-centric cages are more similar to each other, respectively, than 4d-centric and 4a-centric cages.}
    \label{fig:coordination_numbers}
\end{figure}

Studies of argyrodite Li-ion conductors traditionally consider the intercage hops (between 4d-centric cages) as the rate-limiting step \cite{Pecher2010AtomisticSpectroscopy, Hogrefe.2021.with, Rayavarapu.2012.variation, DeKlerk.2016.diffusion, Ding.2025.liquid}. In argyrodites with large halides (bromide or iodide), the size difference between the halide and S effects a segregation of the halide onto 4d sites \cite{Hanghofer.2019.substitutional, Minafra.2020.local, Kong.2010.lithium}. However, in \ce{Li6PS5Cl} S and Cl are similarly sized. Here, the coordination numbers of lithium around the cage centres depend on the cage anion identity rather than on the crystallographic site (Figure~\ref{fig:coordination_numbers}) at all temperatures. S-centric cages have around seven Li-ions, and Cl-centric cages have around five, irrespective of their 4a or 4d location. Furthermore, the distances between the cage anion and lithium are very similar across the two anions and two crystallographic sites. This motivates our symmetric, coarse-grained approach to the statistics of Li-ion hopping events. 

\section{Hopping outcomes strongly depend on residence times}

\begin{figure}[htbp]
    \centering
    \includegraphics[width=\linewidth]{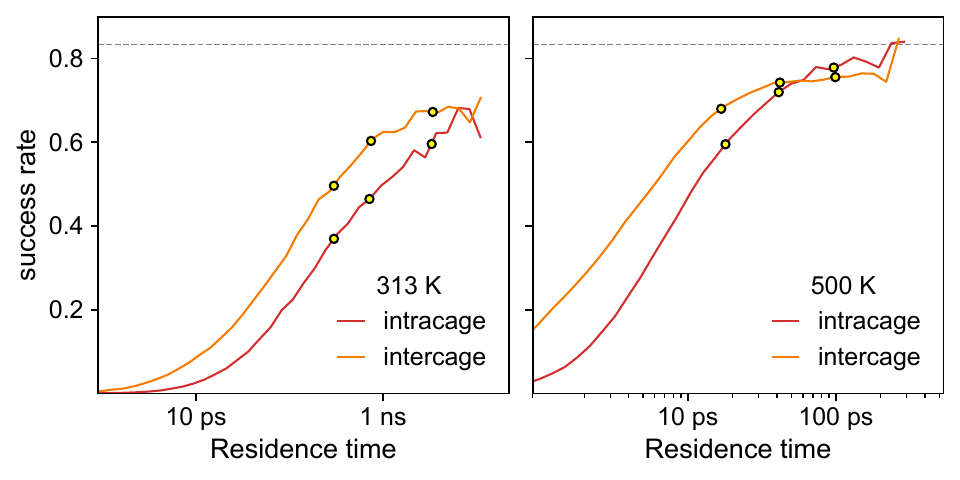}
    \caption{Dependence of hop success rate (probability that the hop does not immediately return to its previous cage) on the hop residence times at (left) \SI{313}{K} and (right) \SI{500}{K}. The dashed grey lines are at 5/6, which represents random hopping on the network in Figure~1 (main text). The yellow dots represent the first moment, 90th, and 99th percentiles of the distributions of non-returning hop residence times. }
    \label{fig:onward-return}
\end{figure}

One of the key metrics characterising ion transport and underpinning the frequency dependence of ionic conductivity and its activation is the timescale dependence of the outcomes of ionic hops. Two outcomes are relevant: ions that immediately return to their origin do not contribute to transport, whereas ions that move on (``non-returning hops") do \cite{Funke.2005.concept, Poletayev.2022.defect}. We track the probability that a given hop returns to its cage of origin as a function of its residence time across all simulated temperatures and hopping locations. We define a success rate as the fraction of hops that do not immediately return, andd resolve it by the hop's residence time. In all cases, faster hops are more likely to immediately return to their cage of origin, while slower hops are more likely to travel onwards and be useful for transport (Figure~\ref{fig:onward-return}). In a network of cages where each has six nearest neighbours, random hops would have a success rate of 5/6, which is never achieved near room temperature, and is only approached for the very slowest hops even at \SI{500}{K}. Near room temperature, over 50\% of the fastest hopping events have an over-50\% probability of immediate return. This analysis confirms that hopping is not directionally random and validates our coarse-grained approach to hopping events, which ignores for example the more local doublet hopping and T5-T4 hopping (although we discuss the latter in a parallel study). 

\begin{figure}[htbp]
    \centering
    \includegraphics[width=\linewidth]{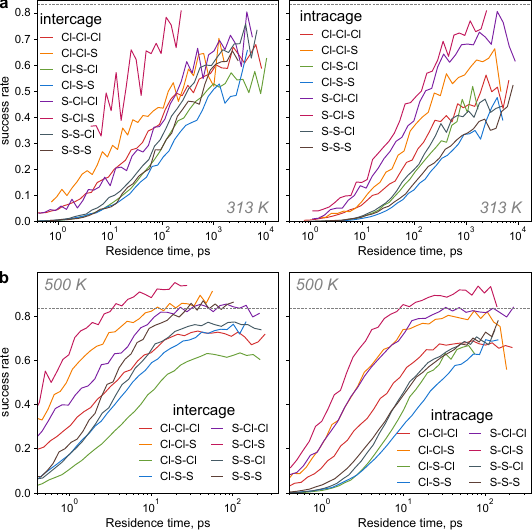}
    \caption{Dependence of hop success rate (probability that the hop does not immediately return to its previous cage) on the hop residence times at (a) \SI{313}{K} and (b) \SI{500}{K}, dis-aggregated by local environment for intercage (left) and intracage (right) hops. The dashed grey lines are at 5/6, which represents random hopping on the network in Figure~1 (main text). }
    \label{fig:onward-return-location}
\end{figure}

The same pattern holds upon dis-aggregation by location, as it does for different locations in $\beta$- and $\beta^{\prime\prime}$-aluminas in our earlier study \cite{Poletayev.2022.defect}. The success rate rises with increasing residence time across all 16 local environments in \ce{Li6PS5Cl} (Figure~\ref{fig:onward-return-location}). This decomposition is consistent with a common, slow relaxation that determines residence-time-dependent success rates across temperatures. Hops around Cl cages tend to have higher success rates for a given residence time than those around S cages, but not a faster relaxation.

\begin{figure}[htbp]
    \centering
    \includegraphics[width=0.6\linewidth]{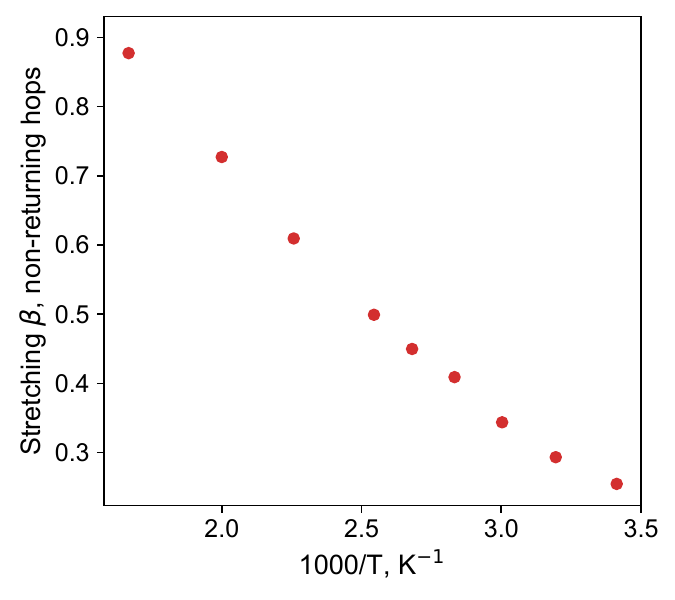}
    \caption{Stretching exponents $\beta$ for the distributions of lifetimes for non-returning hops.}
    \label{fig:stretch-betas}
\end{figure}

\begin{figure*}[htbp]
    \centering
    \includegraphics[width=0.75\linewidth]{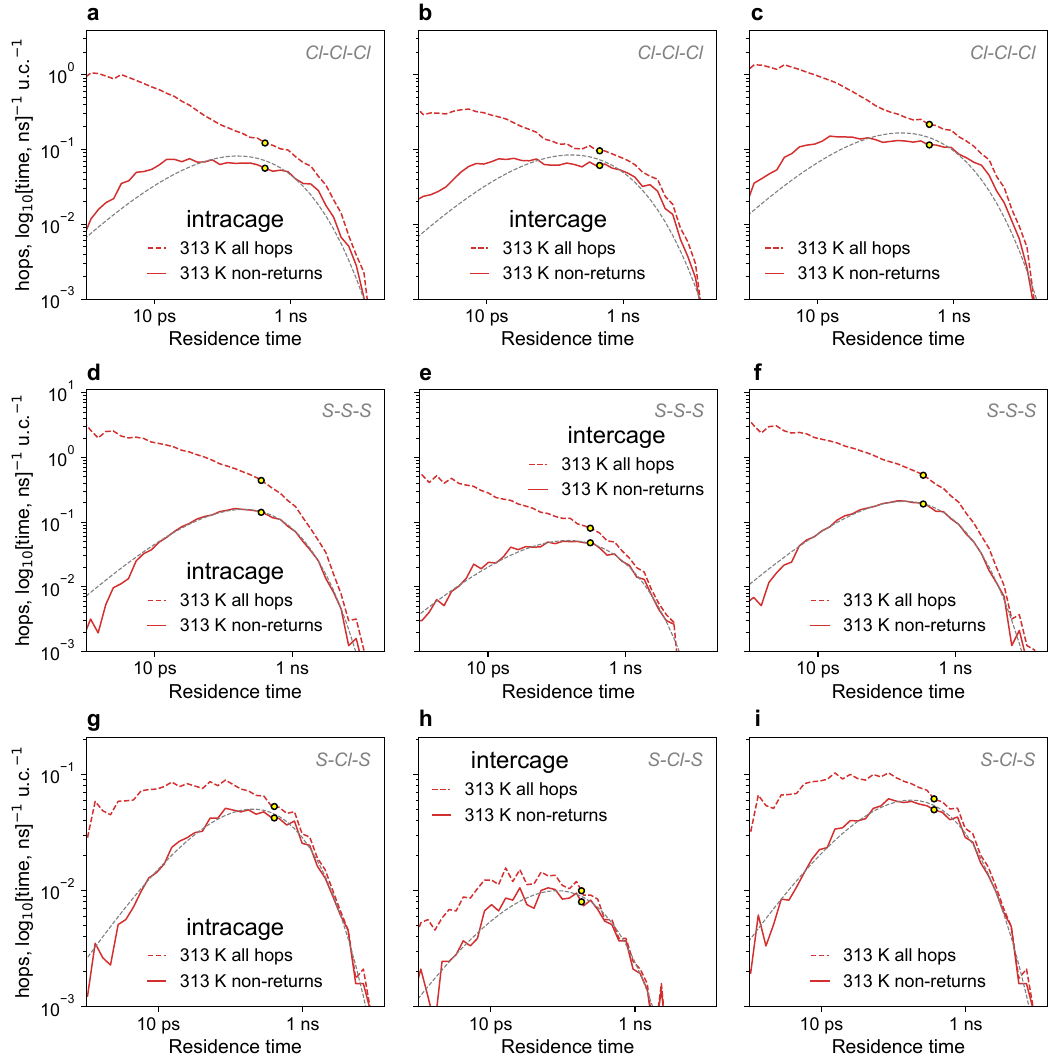}
    \caption{Residence time distributions at \qty{313}{K} for select locations with strongest departures from stretched-exponential distributions (for non-returning hops). Top row (a-c): Cl-Cl-Cl, where the distributions could be multicomponent. Middle row (d-f): S-S-S. Bottom row (g-i): S-Cl-S with the fewest total hops, where the distributions for all hops are furthest from power-law at short residence times and closest to stretched exponentials. Left: intracage, center: intercage, right: intercage and intracage together.}
    \label{fig:stretch_by_location}
\end{figure*}

The stretching exponents $\beta$ for the distributions of non-returning hop lifetimes are increasing with temperature, in a relationship that is close to linear with inverse temperature (Figure~\ref{fig:stretch-betas}), and increases with heating. Table~\ref{tab:stretch_betas_313} shows the location-specific stretching exponents at room temperature. None of the location-resolved distributions approach exponentials (memory-free distributions). Figure~\ref{fig:stretch_by_location} shows hop residence time distributions for select locations with the strongest departures from the overall pattern. 

\begin{table}
    \centering
    \caption{Stretching exponents $\beta$ for location-specific distributions of the residence times of non-returning hops at \qty{313}{K} as defined by the moments of the distributions.}
    \begin{tabular}{ccc}
        \toprule
        Location & intercage & intracage \\
        \midrule
        S-S-Cl & 0.35 & 0.34 \\
        Cl-S-S & 0.30 & 0.35 \\
        S-Cl-Cl & 0.36 & 0.34 \\
        Cl-Cl-S & 0.38 & 0.31 \\
        Cl-S-Cl & 0.29 & 0.38 \\
        Cl-Cl-Cl & 0.30 & 0.31 \\
        S-S-S & 0.36 & 0.41 \\
        S-Cl-S & 0.34 & 0.38 \\
        \bottomrule
    \end{tabular}
    \label{tab:stretch_betas_313}
\end{table}

\section{Mean-square displacements (MSDs) are (very) slow to converge}

\begin{figure}[htbp]
    \centering
    \includegraphics[width=0.8\linewidth]{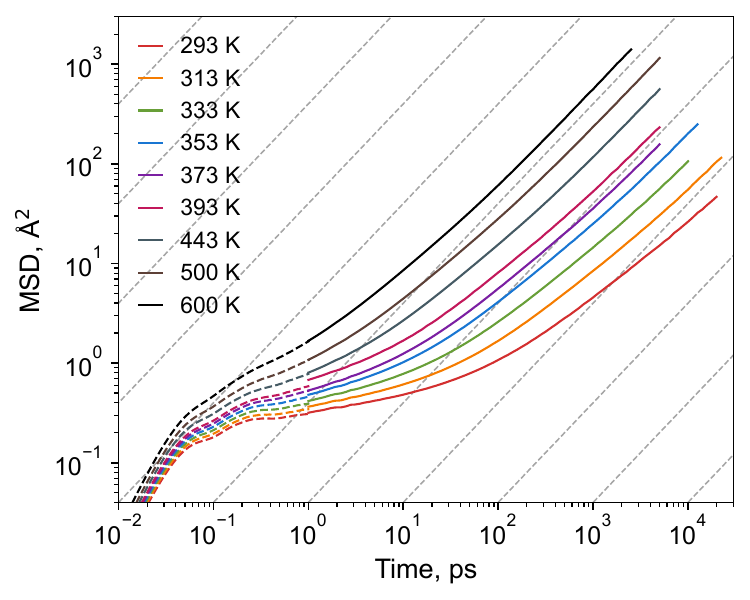}
    \caption{Mean-square displacements (MSD) of Li ions in all MD simulations versus logarithmic time. Diagonal lines highlight linear slopes. Dashed lines at short times come from shorter simulations in the NVT ensemble with the lattice constants set to the average of the long-time NPT simulations.}
    \label{fig:normal_msd}
\end{figure}

Figure~\ref{fig:normal_msd} shows the MSDs of Li ions at all temperatures, averaged over at least 10 sequential chunks of each overall trajectory. Short-timescale MSDs (dashed lines in Figure~\ref{fig:normal_msd}) were evaluated separately with shorter (\qty{200}{ps}) simulations in the isovolumetric (NVT) ensemble with the lattice constants set to the average of the long-timescale NPT simulations. The slope of the MSD near room temperature as calculated from the last five log-spaced points in time does not reach unity, which means the simulations still overestimate the diffusivity at room temperature somewhat, despite the overall satisfactory agreement with experiment. In doing so, our approach to this convergence here is more conservative than in recent studies of the same material \cite{Ding.2025.liquid, Ou.2024.atomistic}. Table~\ref{tab:msd_slopes} shows the slopes; small differences are due to the differing lengths of simulations across temperatures as it made no sense to run simulations above \qty{400}{K} for as long as near \qty{300}{K}. We note, however, that the power-law slope of MSD versus time being substantially below unity for root-mean-square displacements surpassing a full unit cell length, as in our simulation at \qty{313}{K}, is in itself evidence for significant heterogeneity in transport. We did not examine the correlation of the stochastic diffusion coefficient \cite{Song.2019.transport, Poletayev.2022.defect} due to the non-smooth nature of the potential-energy landscape of the MLIPs, which results in unphysical features at short timescales.
 
\begin{table}
    \centering
    \caption{Power-law slopes of the MSD versus time from 10 splits of each trajectory.}
    \begin{tabular}{cc}
        \toprule
        Temperature, K & Slope \\
        \midrule
        293 & 0.809 \\
        313 & 0.909 \\
        333 & 0.934 \\
        353 & 0.945 \\
        373 & 0.956 \\
        393 & 0.919 \\
        443 & 0.973 \\
        500 & 0.996 \\
        600 & 0.979 \\
        \bottomrule
    \end{tabular}
    \label{tab:msd_slopes}
\end{table}

\section{Activation of non-returning hop lifetimes suggests dynamic facilitation}

\begin{figure}[htbp]
    \centering
    \includegraphics[width=0.99\linewidth]{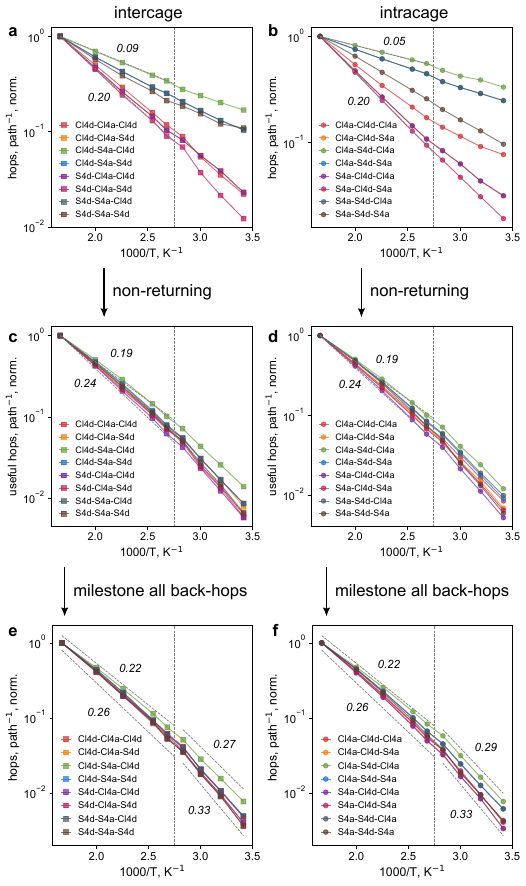}
    \caption{Activation energies for (left) intercage and (right) intracage hop rates. (a,b) all hops, (c,d) non-returning hops, (e,f) for trajectories with all back-hops recursively milestoned out. Guidelines with activation energies are shown in eV.}
    \label{fig:ea_coarsegrain}
\end{figure}

The activation energies for location-resolved non-returning hop rates are much more closely distributed than activations of simple hopping rates (Figure~\ref{fig:ea_coarsegrain}): in the high-temperature regime above \qty{353}{K}, the dispersion is \qtyrange{190}{240}{meV} rather than \qtyrange{50}{200}{meV} for all hops. These activation energies are also closer to that of overall diffusion (\qty{0.26}{eV} in the high-temperature regime). The smaller spread is consistent with a higher prevalence of returning hops, which do not contribute to long-range transport, among the faster and less activated ``excitation" locations, and with the collective nature of hopping manifesting in a convergence of local activations towards a common average. These averages are not significantly different between intercage and intracage hops, which suggests that neither alone serves as a rate-limiting step for transport. These activation energies are also significantly more similar to each other than predictions from nudged elastic band calculations \cite{Payne.2025.multilength} or bond-valence sum calculations \cite{Rayavarapu.2012.variation}, again consistent with the dominant collective nature of ion transport in \ce{Li6PS5Cl} remaining unaccounted for by the assumptions inherent to these methods as commonly used. Furthermore, nearly all locations show an increase in the Arrhenius activation at or below \SI{353}{K} for non-returning hops. However, the activations in Figure~\ref{fig:ea_coarsegrain}cd are still below those for overall diffusion (main text, Figure~1b); the rates in Figure~\ref{fig:ea_coarsegrain}cd exclude the times an ion spends undergoing there-and-back hopping in between non-returning hops. This suggests that while they are not contributing to transport directly, the there-and-back hops could assist with the subsequent, or neighbouring, non-returning hopping, i.e., they could facilitate it. 

Recursively milestoning all pairs of there-and-back hops yields the closest correspondence between hopping rate activations and the overall activation energy for diffusion at \qty{0.26}{eV} in the high-temperature regime, and correspondingly \qtyrange{0.27}{0.33}{eV} near room temperature (compare Figure~\ref{fig:ea_coarsegrain}ef with Figure~1b in the main text). However, this match comes at the expense of losing all local information that may distinguish hopping locations from each other: nearly all location-specific activation energies collapse to the overall average. This trade-off between local information and reproduction of macroscopic observables again illustrates the manybody, collective nature of ion transport in \ce{Li6PS5Cl}.

\section{Activation energies for diffusion are consistent across multiple inference methods}
\label{sec:gs_timescales}

\begin{figure}[htbp]
    \centering
    \includegraphics[width=0.99\linewidth]{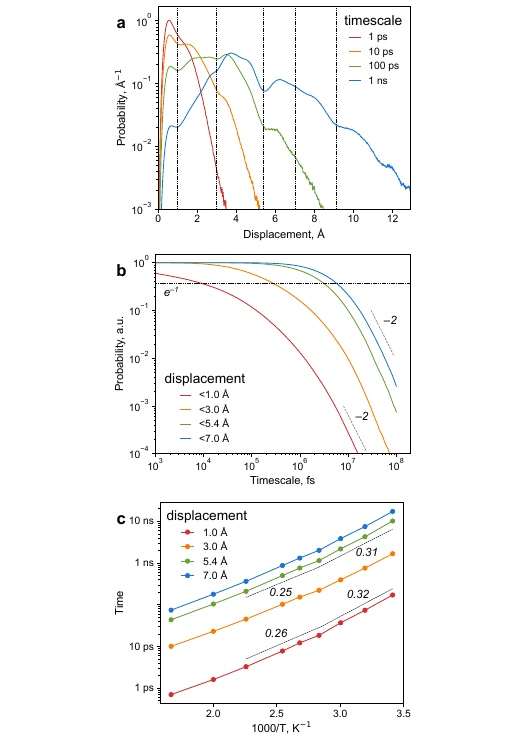}
    \caption{Characterisation of lithium diffusion using the self part of the van Hove correlation function, $G_S$. (a) Spectra of lithium displacements at \qty{313}{K} for ps-ns timescales. Thresholds corresponding to displacements of \qtylist{1;3;5.4;7;9.1}{\angstrom} are highlighted as vertical lines. (b) Decay of radially integrated probabilities of ion displacements remaining below the first four thresholds from panel (a), i.e., survival probabilities, at \SI{313}{K}. (c) First moments of the time decays, i.e., survival times, for the four displacements in (b) across simulated temperatures, with Arrhenius activation energies in eV as guidelines.}
    \label{fig:gs_timescales}
\end{figure}

The self-part of the van Hove function ($G_S$) provides a location-agnostic, continuum-based description of diffusion dynamics of the mobile ions and affords a comparison with the discretised hopping-centric analyses. Spectra of $G_S$ highlight hopping bottlenecks as dips, with prominent ones highlighted in Figure~\ref{fig:gs_timescales}a. The inter-cage hopping distance here follows the threshold at \qty{3}{\angstrom}. A complete translation to a corresponding position in a neighbouring cage, which necessarily comprises both intercage and intracage hopping, corresponds to \qty{7}{\angstrom}. With these thresholds identified, radially integrated $G_S$ for displacements shorter than their values corresponds to survival probabilities for these length scales (Figure~\ref{fig:gs_timescales}b) \cite{Poletayev.2022.defect}. This treatment is analogous to the use of cage correlation functions in the glass-forming and supercooled liquids literature \cite{Rabani.1999.direct, Pastore.2016.cage}. 

First moments of the survival time distributions, obtained by integration, offer representative timescales for ionic displacements. The Arrhenius activations extracted from these survival times are consistent with each other (Figure~\ref{fig:gs_timescales}c) and with the activation energies extracted using a conventional analysis of mean-squared displacements, except for a slight under-estimation for lower temperatures and higher displacements. Notably, this method yields correct activations even for short displacements, which would be severely underestimated if using 1/e decay times, for example the discrepancy for \qty{1}{\angstrom} at \qty{313}{K} is about a factor of 10. This is a signature of local heterogeneity of the diffusion landscape, which manifests in the long-tailed shapes of survival-time distributions in Figure~\ref{fig:gs_timescales}b and in their long-time power-law behaviour. Fitting these distributions to the stretched-exponential form would also underestimate the survival times, as in our earlier work \cite{Poletayev.2022.defect} and other literature on anomalous transport \cite{Jeon.2016.protein, Pandit.2022.single}. For all displacements, ergodic behaviour with the survival time distributions decaying at least as time$^{-2}$ is achieved on timescales of the order of \SI{10}{ns} at \qty{313}{K}. These timescales correspond to displacements of about \qty{7}{\angstrom}. This result is consistent with our other analyses showing that only a sequence of multiple hopping events can constitute one step of a macroscopically defined random walk for the mobile ions, whereas individual hopping events themselves are insufficient. This result is also consistent with the unimportance of the choice of specific displacements for calculating survival times and ergodicity analysis: survival times for even short displacements converge as slowly as for longer ones \cite{Poletayev.2022.defect}.

The absolute magnitudes of transport coefficients present higher interest than their thermal activations, but require picking an effective radius that an ion must travel to count as having ``relaxed". For example, calculating relaxation times $\langle \tau \rangle$ for the Maxwell relation $\sigma_{d.c.}=\varepsilon_0 \varepsilon_\infty \langle \tau \rangle^{-1}$ \cite{Angell.1990.dynamic, Angell.1992.mobile} from $G_S$ using different displacement radii corresponding to hopping over 1-2 sites yielded different magnitudes of conductivity for $\beta$-aluminas \cite{Poletayev.2022.defect}. Unfortunately, the high-frequency permittivity has not been accurately measured for \ce{Li6PS5Cl}, with dielectric relaxation at \SI{173}{K} \cite{Hanghofer.2019.substitutional} coming closest. However, colder measurements yet would be necessary to ensure separation between the main relaxation frequency and the high-frequency limit of the measurement \cite{Angell.1990.dynamic}. Nonetheless, since the activation energies for the above estimators of $\langle \tau \rangle$ agree with those of tracer diffusion rather than conduction, and since the activation of conduction is higher near room temperature, collective correlations (i.e., correlation between mobile ions) contribute to a decrease with heating in the effective distance that an ion must travel to complete such a relaxation in this formalism.

\section{Trends in activations and success rates for intercage hops are independent of the Arrhenius regime}

\begin{figure}[htbp]
    \centering
    \includegraphics[width=0.65\linewidth]{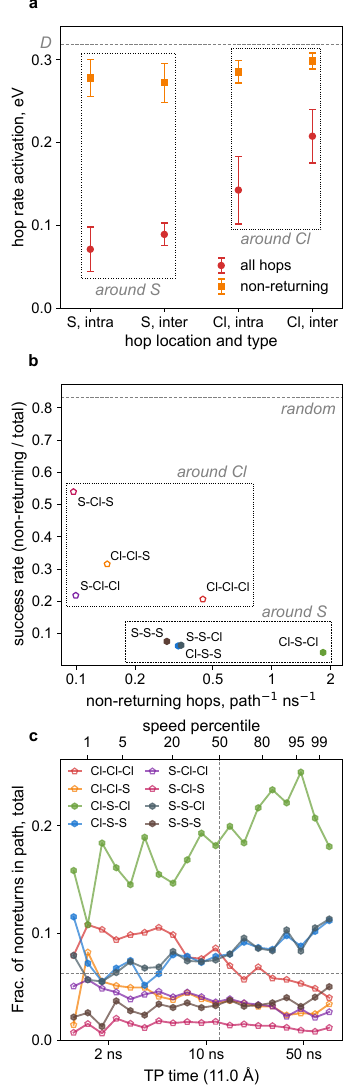}
    \caption{Long-range transport at \qty{313}{K}. (a) Activation energies for all hops (red, squares) and non-returning hops (orange, circles) aggregated by inter-/intracage and which cage anion the hop orbits (S or Cl). Each symbol is the average of four locations, with the st. dev. as error bars. The grey dashed line denotes the activation energy for the overall diffusivity, $D$. (b) Location-resolved hop success rates versus absolute per-path rates of non-returning intercage hops for all eight locations. Locations are labelled directly, and grouped by cage anion: around S (filled, hexagon) or around Cl (empty, pentagon). (c) Prevalence of intercage hops in translation paths at \qty{313}{K} by location, versus the translation-path duration (``TP time"). Colours and symbols are as in (b). The vertical dashed line denotes the median TP time, and the horizontal dashed line denotes the average prevalence of a hopping location (1 in 16).}
    \label{fig:activation_success_room}
\end{figure}

Figure~\ref{fig:activation_success_room}, in correspondence to Figure~3 in the main text and to Figure~\ref{fig:ea_coarsegrain}, shows the room-temperature activations for all hops and non-returning hops. These are representative of the lower-temperature Arrhenius regime (main text, Figure~1b). The overall pattern for activations, location-resolved success rates, and prevalences of locations in long-range paths is the same as at \qty{500}{K}. The only significant difference is the larger prevalence of Cl-S-Cl locations. 

\section{Success rates and relative prevalences of intracage hopping locations in translation paths follow the same trends as intercage hops}

\begin{figure}[htbp]
    \centering
    \includegraphics[width=0.99\linewidth]{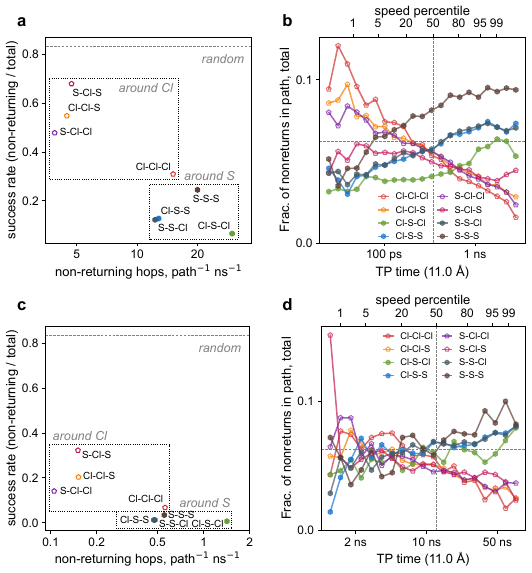}
    \caption{Intracage hops in long-range transport. Success rates of intracage hops (a,c) and their prevalence in 11-Å~TPs. Top row: elevated temperature (\qty{500}{K}), bottom row: room temperature (\qty{313}{K}).}
    \label{fig:success_intra}
\end{figure}

The success rates for intracage hops (Figure~\ref{fig:success_intra}) show the same pattern as for intercage hops (main text Figure~3b and Figure~\ref{fig:activation_success_room}b). At both room and elevated temperatures, the hops around S centres are more numerous and carry less chance of success than hops around Cl centres. Intracage hop locations contribute more uniformly to long-range transport than intercage hop locations. At \qty{313}{K}, the former are nearly identical across the faster half of 11-Å TPs, whereas for the slower half the S-centric locations contribute more strongly. This pattern is consistent with loops predominantly occurring around S centres. At elevated temperatures, \sa-\sd-\sa locations are especially significant for slower TPs (Figure~\ref{fig:success_intra}b), which is consistent with the temperature-dependent neutron scattering signature of this location (Section~\ref{sec:s-cage_assign}) and this location's importance for the non-Arrhenius behaviour of transport rates. 

\section{Loops in translation paths correlate with S-centred cages}

\begin{figure}[htbp]
    \centering
    \includegraphics[width=0.99\linewidth]{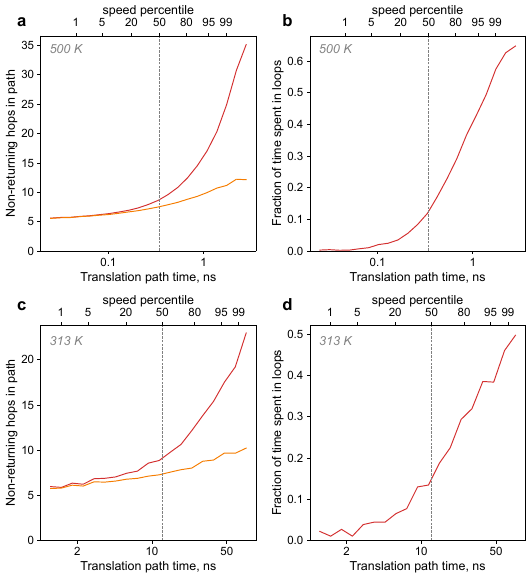}
    \caption{Loops in long-range transport. Left (a,c): numbers of non-returning hops in TPs of length \qty{11}{\angstrom} correlate with path time for the slower half of the distribution (orange), but the majority of them are eliminated when loops are milestoned out (red). Right: fraction of TP time spent in loops rises for the slower part of the distribution. Top row: \qty{500}{K}. Bottom row: \qty{313}{K}.}
    \label{fig:tp_loops}
\end{figure}

Plotting the numbers of hops in TPs (example length \qty{11}{\angstrom} as in all other analyses) resolved by the path completion time offers an estimate of the time lost to loops. Since overall transport is three-dimensional, the probability of revisiting the origin is decreasing with path cutoff length, and we exclude it explicitly by construction. The faster (Cl-rich) half of TPs has nearly no loops, whereas the slower (S-rich) half has a progressively increasing number of non-returning hops contributing to loops, which we can milestone out (Figure~\ref{fig:tp_loops}ac). The median TP loses only about 15\% of time to loops, but the slowest paths lose about half the time (Figure~\ref{fig:tp_loops}bd). This trend holds at all temperatures. We remind that this analysis uses exclusively non-returning hops. 

\section{S-cage lithium ions have a distinct vibrational signature}
\label{sec:s-cage_assign}

\begin{figure}[htbp]
    \centering
    \includegraphics[width=0.99\linewidth]{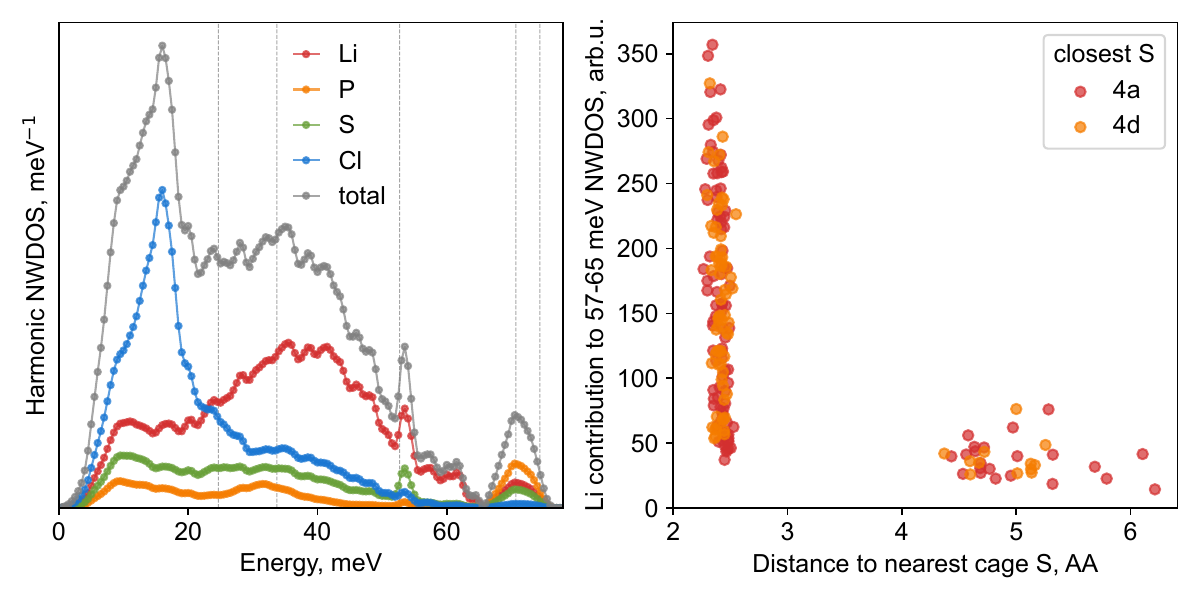}
    \caption{Signatures of Li in S-centered cages in inelastic neutron scattering. (left) Neutron-weighted density of states for \ce{Li6PS5Cl}, with room-temperature experimental Raman frequencies as vertical lines. (right) Relative contributions of individual Li ions to scattering near \qty{60}{meV}, resolved by distances to their closest S cage centers.}
    \label{fig:scage_ins}
\end{figure}

While lithium ions contribute negligibly to infrared or Raman spectra due to their low polarizability, they can be detected with inelastic neutron scattering (INS). We computed the harmonic vibrational spectra of relaxed structures of $2 \times 2 \times 2$ supercells of anion-disordered \ce{Li6PS5Cl} using the \textsc{ase} Phonons module \cite{HjorthLarsen2017.ase}. The neutron-weighted vibrational density of states near and just above \SI{60}{meV} is attributable exclusively to Li ions (Figure~\ref{fig:scage_ins}, left). Recently these vibrations were detected by INS \cite{Ding.2025.liquid}, although interpreted as \ce{PS4} vibrations that occur near \SI{70}{meV} instead (\qtyrange{570}{600}{cm^{-1}}, compare Figure~\ref{fig:vdos}, Figure~\ref{fig:scage_ins} and Ref.~\cite{Zhou.2020.observation}). The 60-meV lithium INS peak loses intensity and dissolves at \SI{400}{K} and above in experiment \cite{Ding.2025.liquid}: anharmonic couplings decrease the lifetimes of these vibrations at those temperatures.

Dis-aggregating the vibrational spectra by the cage locations of individual Li ions indicates that only those Li belonging to S-centered cages are responsible for this spectral region (Figure~\ref{fig:scage_ins}, right). Confidence in our assignment is possible by the precise match of peaks in the computed vibrational density of states to known experimental Raman vibrations (Section~\ref{sec:benchmarks} above).

In the harmonic calculation, we group the contributions of individual lithium ions to this feature by their location, in the same formalism of each lithium belonging to a 4a cage and a 4d cage (Table~\ref{tab:60meV_cages}). Indeed, the strongest contributions come from S-centered cages. Of these, the (\cld,  \sa) locations are expected to be fluid by room temperature, as evidenced by the disproportionately frequent hopping between them. Of the remaining lithium ions, those in (\sd, \sa) locations make the dominant contribution both by strength and by overall ion count. The onset of their effective involvement in transport at \qtyrange{350}{400}{K} in our simulation, nudged and facilitated by faster lithium ions in neighbouring locations, is consistent with increased fluidity of Li in these cages and decay of this feature in INS. We conclude that our simulation is consistent with the available INS evidence, and that the change in the dynamics of S-centric cages is responsible for the change in the Arrhenius activation of transport rates in \ce{Li6PS5Cl}.

\begin{table}
    \centering
    \caption{Cage-resolved contributions of lithium ions to the neutron-weighted density of states near \qty{60}{meV}. Ion counts are per-192 for a $2 \times 2 \times 2$ supercell.}
    \begin{tabular}{cccc}
        \toprule
        4d anion & 4a anion & strength, arb.u. & count \\
        \midrule
        Cl & Cl & $38 \pm 14$ & 34 \\
        Cl &  S & $134 \pm 75$ & 70 \\
        S  & Cl & $123 \pm 63$ & 28 \\
        S  & S  & $200 \pm 72$ & 60 \\
        \bottomrule
    \end{tabular}
    \label{tab:60meV_cages}
\end{table}

\section{Collective correlation factor \ccf~is very slow to converge}

\begin{figure*}[htbp]
    \centering
    \includegraphics[width=0.99\linewidth]{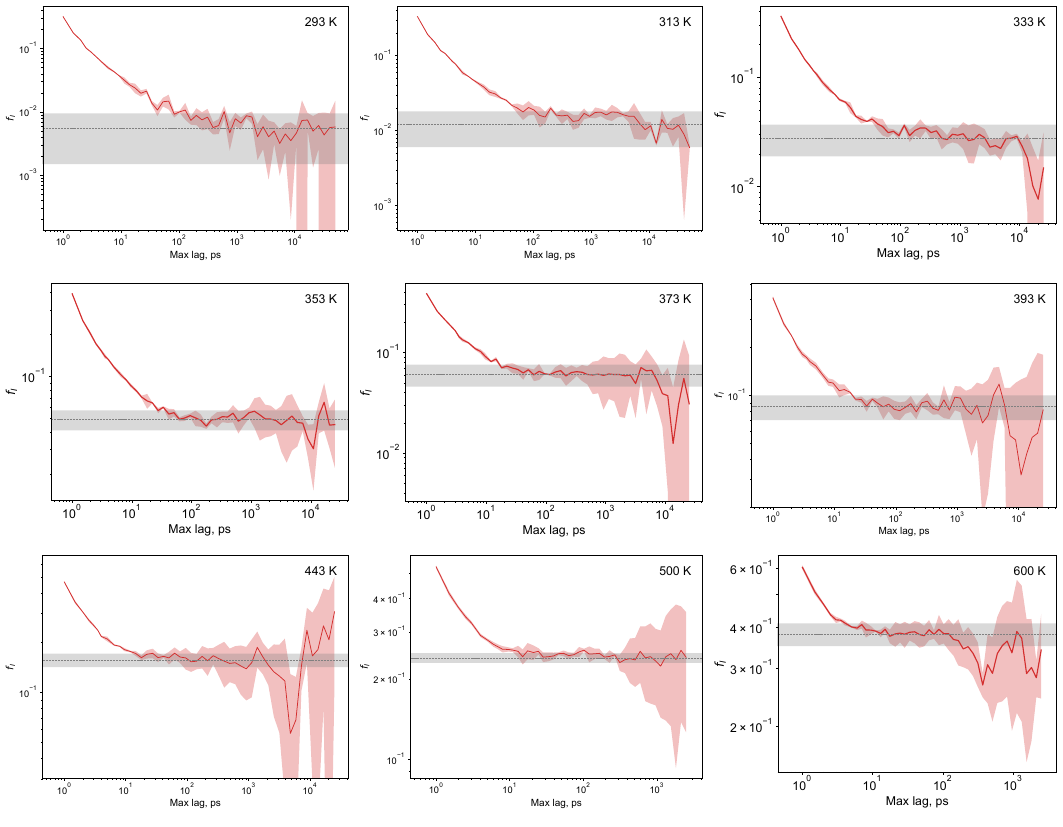}
    \caption{Convergence of the collective correlation factor \ccf~at all simulated temperatures. The red shaded region represents the st.dev. over samples and across three dimensions. The grey shaded region is the uncertainty for the estimate of \ccf.}
    \label{fig:ccf_convergence}
\end{figure*}

It should be necessary for the collective correlation factor \ccf~to converge to a constant value for the a.c. conductivity to also reach its infinite-time (d.c.-limit) constant value. Experimentally, this takes nanoseconds when electrochemical impedance reaches the dispersive Jonscher regime just below room temperature \cite{Hanghofer.2019.substitutional}. However, this implies that very long simulations at room temperature are required; we have simulated \SI{200}{ns} at \SI{313}{K} and \SI{293}{K} to afford averaging over multiple independent trajectories of length over \SI{10}{ns} each, representing \SI{100}{MHz} frequencies, which are less than two decades removed from the limit of typical impedance instruments (\qtyrange{2}{10}{MHz}). Indeed, time lags surpassing \SI{10}{ns} are required to converge \ccf~from hop counting at temperatures approaching ambient (Figure~\ref{fig:ccf_convergence}). 

\bibliography{library}